\documentclass[aps,prd,reprint,nofootinbib,amsmath,amssymb,longbibliography]{revtex4-2}
\usepackage[dvipsnames]{xcolor}
\definecolor{cadmiumgreen}{rgb}{0.0, 0.42, 0.24}

\usepackage{amsmath,amssymb,mathtools}
\usepackage{bm}
\usepackage{graphicx}

\usepackage{tikz}
\usetikzlibrary{arrows.meta,calc,decorations.pathmorphing,decorations.markings}
\usepackage[colorlinks=true,citecolor=blue,linkcolor=cadmiumgreen,urlcolor=blue]{hyperref}

\tikzset{
    vector/.style={
        draw,
        line width=0.8pt,
        line cap=round,
        decorate,
        decoration={
            snake,
            amplitude=1.8pt,
            segment length=4pt
        }
    },
    massive/.style={line width=0.7pt},
    causArrow/.style={
        postaction={decorate},
        decoration={
            markings,
            mark=at position #1 with{
                \arrow[xshift=2pt,scale=0.7]{Latex}
            }
        }
    },
    causArrow/.default=0.5
}

\newcommand{\braidfanbase}{%
  \foreach \a in {0,60,120,180,240,300}{\draw[thick] (0,0)--(\a:2.5);}%
  \fill (0,0) circle (1.2pt);%
  \node at (30:1.55)  {\tiny $\tau_1<\tau_2<\tau_3$};%
  \node at (90:1.55)  {\tiny $\tau_2<\tau_1<\tau_3$};%
  \node at (150:1.55) {\tiny $\tau_2<\tau_3<\tau_1$};%
  \node at (210:1.55) {\tiny $\tau_3<\tau_2<\tau_1$};%
  \node at (270:1.55) {\tiny $\tau_3<\tau_1<\tau_2$};%
  \node at (330:1.55) {\tiny $\tau_1<\tau_3<\tau_2$};%
  \node[anchor=west]       at (0:2.55)   {\scriptsize $\tau_2=\tau_3$};%
  \node[anchor=south west] at (60:2.55)  {\scriptsize $\tau_1=\tau_2$};%
  \node[anchor=south east] at (120:2.55) {\scriptsize $\tau_1=\tau_3$};%
  \node[anchor=east]       at (180:2.55) {\scriptsize $\tau_2=\tau_3$};%
  \node[anchor=north east] at (240:2.55) {\scriptsize $\tau_1=\tau_2$};%
  \node[anchor=north west] at (300:2.55) {\scriptsize $\tau_1=\tau_3$};%
}

\newcommand{\pbar}{\bar p}
\newcommand{\Cdot}{\mathbin{\cdot}}
\definecolor{fanblue}{RGB}{117,174,219}
\definecolor{fangreen}{RGB}{135,196,153}
\definecolor{fanyellow}{RGB}{239,211,111}
\definecolor{fanpurple}{RGB}{177,145,201}
\definecolor{fanred}{RGB}{226,117,104}
\definecolor{highlight}{RGB}{232,126,61}
\definecolor{polyfill}{RGB}{225,231,236}
\definecolor{polyfilltwo}{RGB}{207,218,226}
\begin{document}
\vspace*{-1.5cm}
\begin{flushright}
    QMUL-PH-26-46
\end{flushright}

\title{Geometry of classical Magnus amplitudes}
\author{S\'{e}bastien MacDonald}
\email{s.t.macdonald@qmul.ac.uk}
\affiliation{Centre for Theoretical Physics and Astronomy, Department of Physics and Astronomy, 
Queen Mary University of London, Mile End Road, London E1 4NS, United Kingdom}

\begin{abstract}
We uncover a geometric structure underlying the classical limit of the Magnus expansion. Causal orderings of Schwinger proper times divide proper-time space into regions whose geometry determines the Murua coefficients of directed trees. Dual to this geometry, the kinematic dependence arises as the volume of a weighted permutohedron. Causality and kinematics thus emerge as complementary aspects of a single polytope.

\end{abstract}

\maketitle

\section{Introduction}

Scattering amplitudes have become powerful tools for extracting classical physics from quantum field theory, particularly in the study of the gravitational two-body problem. The formalism of Kosower, Maybee and O'Connell (KMOC)~\cite{Kosower:2018adc,Cristofoli:2021vyo} relates classical observables to on-shell scattering amplitudes and has led to the computation of gravitational scattering waveforms~\cite{DeAngelis:2023lvf,Brandhuber:2023hhy,Herderschee:2023fxh,Elkhidir:2023dco,Brunello:2024ibk,Brunello:2025eso}. Complementary approaches include worldline effective field theory~\cite{Kalin:2020mvi} and worldline quantum field theory (WQFT)~\cite{Mogull:2020sak,Jakobsen:2021smu,Jakobsen:2021zvh}. In WQFT, the causal structure of classical observables is manifest at the diagrammatic level, with all retarded propagators directed towards the outgoing leg representing the observable~\cite{Jakobsen:2022psy}. The causal structure of classical observables has also been investigated directly in quantum field theory through asymptotic observables and causal response functions
~\cite{Caron-Huot:2023vxl,Biswas:2024Causal}. Further connections between the amplitude and worldline formulations have been established in~\cite{Damgaard:2023vnx,Capatti:2024bid,Haddad:2025cmw}.

A recurring challenge in extracting the classical limit of scattering amplitudes is the separation of genuinely new classical information from iterations of lower-order interactions, which give rise to hyperclassical contributions. Different approaches to this problem have been developed, including effective field theory methods~\cite{Bern:2019nnu,Bern:2019crd,Damgaard:2019lfh,Brandhuber:2021eyq}, the relation between scattering amplitudes and the radial action~\cite{Bern:2021dqo,Bern:2021yeh}, eikonal methods~\cite{DiVecchia:2023frv,DiVecchia:2022piu,Luna:2023uwd,Ajith:2024fna,Du:2024rkf}, and the exponential representation of the $S$-matrix~\cite{Damgaard:2021ipf,Damgaard:2023ttc}. In the high-energy regime, complementary developments have employed Regge theory to organise classical gravitational amplitudes and radiation
~\cite{Alessio:2025HighEnergy,Alessio:2026Regge,
Buccioni:2026Regge}. 

While perturbative calculations of the $S$-matrix are conventionally organised through the Dyson series~\cite{Dyson:1949bp}, the Magnus expansion~\cite{Magnus:1954zz,Blanes2009,Ebrahimi_Fard_2025} instead writes
\begin{equation}
    \hat S=\exp(i\hat N/\hbar)\,,
\end{equation}
where the Magnusian $\hat N$ is built from nested commutators
of the interaction Hamiltonian $H_I$~\cite{Arnal_2018}. The classical counterpart of $\hat N$ generates classical scattering through nested Poisson brackets~\cite{Kim:2024svw,Kim:2025hpn,Kim:2025olv,Alessio:2025flu}. Its relation to the classical on-shell action and the eikonal phase has been investigated~\cite{Kim:2025gis,Haddad:2025cmw,Kim:2025sey}. Further developments include phase-space descriptions of the $S$-matrix~\cite{Kim:2025ebl,Moynihan:2026xmv}  and the formulation of the Magnus expansion within WQFT~\cite{Gonzo:2026yha,Gonzo:2026nxj}. 

In relativistic quantum field theory, the nested commutators
of the Magnus expansion combine with time-ordering theta functions into retarded and advanced propagators, and matrix elements of
$\hat N$ define Magnus amplitudes~\cite{Brandhuber:2025igz}. Recent developments also include a formulation of classical dynamics in terms of the Stratonovich--Weyl correspondence~\cite{Ochirov:2026ixx}, and the adaptation of generalised unitarity methods to the computation of Magnus amplitudes~\cite{Kim:2026wyv}. An important application of the exponential representation of the $S$-matrix has been the study of classical gravitational Compton scattering, with recent calculations reaching fifth post-Minkowskian order and incorporating spin effects~\cite{Bautista:2026qse,Bautista:2026fcp,Brunello:2026rdk,Brunello:2026lzf,Bautista:2026Kerr}.

A central feature of the Magnus expansion is the appearance of combinatorial weights associated with directed graphs, known as Murua coefficients. These coefficients originate in the study of Lie series and the Hopf algebra of rooted trees~\cite{Murua_2006,CALAQUE2011282}. In the context of classical scattering, the construction was extended to non-rooted trees~\cite{Kim:2024svw}, where the classical eikonal was organised as a sum over oriented tree graphs, with edges corresponding to retarded and advanced worldline propagators. These coefficients have recently been employed in the computation of gravitational Compton scattering and the spinning 4PM Magnusian~\cite{Bautista:2026fcp,Bautista:2026Kerr,Gonzo:2026nxj}. Their combinatorial structure has also been investigated through recursive diagrammatic algorithms~\cite{Guo:2026xaw,Ochirov:2026ixx} and a Hopf-algebraic construction for general graphs~\cite{Guo:2026hyi}.

Recently, the classical limit of tree-level Magnus Compton amplitudes was studied in a scalar theory~\cite{Brandhuber:2026dkd}. Using Schwinger parametrisation, a correspondence was established between the quantum field theory and WQFT descriptions. Importantly, all hyperclassical contributions were shown to cancel at the level of the Schwinger proper-time integrand. At classical order, contributions that would give rise to cubic and higher powers of linearised propagators also cancel. Both cancellations follow from the action of an operator on the algebra of permutations known as the adjoint first Eulerian idempotent. 

The surviving classical contributions are organised into spanning trees, i.e.\ connected graphs without cycles that link all emitted particles. The undirected trees carry the kinematic information, while the orientations of their edges carry the causal information. The correspondence with WQFT also provided a new expression for the Murua coefficients of general directed trees in terms of those of directed chains. The same kinematic tree structures also arise in ordinary classical scalar multiple-emission amplitudes, which have recently been studied in the context of higher-loop two-to-two scattering in the probe limit~\cite{Bautista:2026ozj}.

A natural question is whether there exists a more intrinsic description of Magnus amplitudes, in which their causal and kinematic structures emerge from a common underlying principle. Such a description could provide a more efficient starting point for constructing these amplitudes at loop level and in theories with more involved kinematic structures, such as scalar QED and gravity. In this paper we take a first step in this direction by investigating the geometry underlying classical Magnus amplitudes in a scalar model.

Geometric approaches have played an important role in the study of scattering amplitudes, from  Witten's twistor space formulation~\cite{Witten:2003nn} to the amplituhedron and related positive geometries~\cite{Arkani-Hamed:2013jha}, and more recently to polytopes in kinematic space~\cite{Arkani-Hamed:2017mur}. Related geometric structures have also been identified in cosmology,
where polytopes encode the structure of the cosmological
wavefunction~\cite{Arkani-Hamed:2017fdk,Arkani-Hamed:2024jbp,Ardila-Mantilla:2026cbo}
and provide a geometric description of time
evolution~\cite{Arkani-Hamed:2026fev}.
Permutohedra have also appeared in the organisation of
quasi-shuffle structures and BCJ numerators. In a heavy-mass
effective field theory~\cite{Cao:2022vou}, their faces encode
the combinatorics and factorisation of numerator terms. Related geometric structures have recently arisen in causal representations of Feynman energy integrals~\cite{Rios-Sanchez:2026qvi}.

Remarkably, we find that the causal and kinematic
structures of classical Magnus Compton amplitudes are encoded by the same polytope, the permutohedron.

On the causal side, we consider the regions of Schwinger parameter space selected by the causal prescriptions of propagators. These regions are subdivided into cones corresponding to the possible orderings of proper times. We show that the Murua coefficient of a directed tree can be obtained simply by counting the cones of each dimension contained in its causal region, with a universal weight associated with each dimension. The Murua coefficient is therefore determined by the numbers of cones of each dimension, rather than by the individual total orderings compatible with the tree. The contraction rule and sum rule for Murua coefficients acquire a natural geometric interpretation as intersections of causal regions. We also relate this construction to the first Eulerian idempotent of the Tits algebra. Importantly, the construction is independent of the kinematics and therefore applies equally to Murua-weighted worldline trees in scalar QED and gravity.

On the kinematic side, we begin with a representation of the permutohedron as a sum of line segments. Scaling these segments by the kinematic factors of the amplitude gives a polytope whose volume polynomial reproduces the weighted sum over spanning trees, with each term corresponding to the volume of an individual tile. This also provides a determinant representation of the kinematic polynomial through Kirchhoff's matrix-tree theorem. Soft and collinear limits acquire a simple geometric interpretation through degenerations of the weighted permutohedron. Through the sum rule for Murua coefficients, the kinematic construction also applies to the rational tree structure of ordinary classical scalar multiple-emission amplitudes~\cite{Bautista:2026ozj}.

The geometric connection between causality and kinematics arises because the cones associated with the faces of the permutohedron, collectively known as its normal fan, describe the possible orderings of proper times. The same polytope whose volume encodes the kinematic information therefore also determines the causal regions. Causality and kinematics, rather than being independent ingredients in the construction of classical Magnus amplitudes, emerge as complementary aspects of a common geometric structure.

The paper is organised as follows. In Section~\ref{sec:classical}, we review the classical limit of Magnus Compton amplitudes and the separation of their causal and kinematic structures. In Section~\ref{sec:causality}, we develop the geometric construction of Murua coefficients and discuss its algebraic interpretation. In Section~\ref{sec:kinematics}, we establish the connection to the permutohedron and develop the geometric construction of the kinematic factors, illustrating the
construction and its behaviour under soft and collinear limits through explicit examples. We illustrate the causal construction through explicit five-point examples in Section~\ref{sec:examples}. We conclude and discuss future directions in Section~\ref{sec:conclusions}.

\section{Classical Magnus Amplitudes}
\label{sec:classical}
We consider a massive particle coupled to a massless scalar field $h$, described by the action
\begin{equation}
    S = \frac{1}{2}\int d^Dx\,(\partial h)^2
    -\frac{m}{2}\int d\sigma
    \left(\dot{x}^2(\sigma)-\frac{\lambda}{m^2}h(x(\sigma))\right).
\end{equation}
Expanding the action around a straight-line trajectory, $x^\mu(\sigma)= b^\mu +v^\mu\sigma +z^\mu(\sigma)$, gives rise to interaction vertices involving one scalar field $h$ and an arbitrary number of worldline fluctuations $z^\mu$. At classical order, the diagrams contributing to the emission of $n$ scalars are connected trees with $n-1$ worldline propagators, for example,
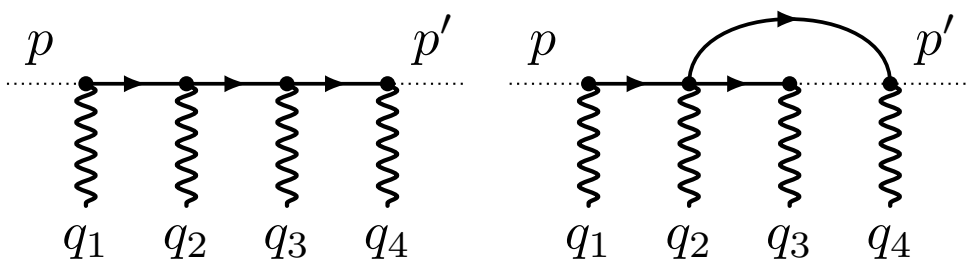
\begin{equation}
\begin{tikzpicture}[
    baseline={([yshift=-0.5ex]current bounding box.center)},
    scale=0.95
]

\begin{scope}

    \draw[densely dotted]
    (-0.55,0) -- (2.65,0);

\node[above] at (-0.32,0) {$p$};
\node[above] at (2.42,0) {$p'$};

    \foreach \i in {1,...,4}{
        \coordinate (a\i) at ({0.7*(\i-1)},0);
        \draw[vector] (a\i) -- ++(0,-0.85)
            node[below] {$q_{\i}$};
    }

    \draw[massive,causArrow] (a1) -- (a2);
    \draw[massive,causArrow] (a2) -- (a3);
    \draw[massive,causArrow] (a3) -- (a4);

    \foreach \i in {1,...,4}{
        \fill (a\i) circle (1.5pt);
    }

\end{scope}

\begin{scope}[xshift=3.5cm]

    \draw[densely dotted]
    (-0.55,0) -- (2.65,0);

\node[above] at (-0.32,0) {$p$};
\node[above] at (2.42,0) {$p'$};

    \foreach \i in {1,...,4}{
        \coordinate (b\i) at ({0.7*(\i-1)},0);
        \draw[vector] (b\i) -- ++(0,-0.85)
            node[below] {$q_{\i}$};
    }

    \draw[massive,causArrow] (b1) -- (b2);
    \draw[massive,causArrow] (b2) -- (b3);
    \draw[massive,causArrow] (b2)
        to[out=90,in=90,looseness=1.1] (b4);

    \foreach \i in {1,...,4}{
        \fill (b\i) circle (1.5pt);
    }

\end{scope}
\end{tikzpicture}
\label{eq:worldline-topologies}
\end{equation}
where the wavy and solid lines denote the massless scalar field $h$ and worldline fluctuations $z^\mu$ respectively. The dotted lines represent the background trajectory. The arrows specify the causal prescriptions of the worldline propagators, and each directed tree $g$ is weighted by its Murua coefficient $\omega(g)$.

We take the massless momenta $q_i$ to be outgoing and parametrise the incoming and outgoing massive momenta symmetrically as
\begin{equation}
    p^\mu=\bar p^\mu+\frac{q^\mu}{2},
    \qquad
    p'^\mu=\bar p^\mu-\frac{q^\mu}{2},
\end{equation}
where $q^\mu=\sum_{i=1}^n q_i^\mu$ and $\bar p\cdot q=0.$

This worldline description emerges from the classical limit of tree-level Magnus Compton amplitudes in the scalar field theory~\cite{Brandhuber:2026dkd}
\begin{equation}
     \mathcal{L} = \frac{1}{2}(\partial\phi)^2-\frac{1}{2}m^2\phi^2+\frac{1}{2}(\partial h)^2+\frac{\lambda}{2}\phi^2 h\,.
 \end{equation}
The cancellation of hyperclassical terms and of classical contributions involving higher powers of linearised propagators leaves precisely the spanning-tree structures expected from WQFT. Moreover, the Murua coefficients of arbitrary directed trees emerge from those of directed chains. Using Schwinger parametrisation, the $(n+2)$-point classical Magnus amplitude takes the form
 \begin{equation}
iN_{n+2}^{\mathrm{class.}}
 {\sim}
\int \prod_{i=1}^{n-1}
d\tau_{i\,i+1}
 \ e^{\,i\sum_{i} D_i\tau_i}
 \!\!\!\!\!\sum_{\hat g\in\mathrm{ST}(K_n)}\!\!\!
 \mathcal \!K_{\hat g}(\tau)
 \,\mathcal C_{\hat g}(\tau).
 \label{eq:classical-schwinger}
 \end{equation}
Here, $K_n$ is the complete graph on $n$ vertices and $\mathrm{ST}(K_n)$ denotes its set of spanning
trees. Each $\hat g\in\mathrm{ST}(K_n)$ is an undirected spanning tree, and $A(\hat g)$ denotes the set of all orientations of its edges. Thus $g\in A(\hat g)$ is a directed tree. We choose a reference orientation $g_0\in A(\hat g)$, and denote by $s(g_0,g)$ the number of edges whose orientation in $g$ differs from that in $g_0$. The kinematic factor is
\begin{equation}
    \mathcal K_{\hat g}(\tau)=\prod_{i\to j\in g_0}
c_{ij}\tau_{ij}\,,
\end{equation}
and the causal factor is
\begin{equation}
    \mathcal C_{\hat g}(\tau)=\sum_{g\in A(\hat g)}
(-1)^{s(g_0,g)}
\omega(g)\,
\Theta_g(\tau)\,.
\end{equation}
The choice of reference orientation $g_0$ does not affect the full expression. We have also defined
\begin{equation}
    D_i= 2\,\pbar\Cdot q_i\,, \qquad
  c_{ij} = q_i\Cdot q_j\,, \qquad \tau_{ij} = \tau_i-\tau_j\,,
\end{equation}
and
\begin{equation}
    \Theta_g(\tau)
    :=
    \prod_{i\to j\in g}
    \theta(\tau_j-\tau_i)\,.
\end{equation}
For a given spanning tree, the $n-1$ proper-time differences associated with its edges form a set of independent integration variables. The integrations therefore factorise into contributions of the form
\begin{equation}
    \int_{-\infty}^{\infty}d\tau\,
    \theta(\sigma\tau)\,\tau\,
    e^{iD\tau}
    =
    -\sigma\frac{1}{(D+i\sigma\varepsilon)^2}.
\end{equation}
Here $\sigma =\pm1$ specifies the causal prescription. Each edge of the tree thus gives rise to a squared linearised propagator, in agreement with the WQFT Feynman rules.

The Schwinger representation~\eqref{eq:classical-schwinger} thus separates the classical Magnus amplitude into causal information carried by the directed orientations and kinematic information carried by the underlying spanning tree.

\section{Causality: braid cones and order polynomials}
\label{sec:causality}
\subsection{Geometric construction of Murua coefficients}

The integrand in~\eqref{eq:classical-schwinger} is invariant under a simultaneous translation of all proper times,
\begin{equation}
    \tau_i\longmapsto \tau_i+a\,,
    \qquad i=1,\ldots,n\,.
\end{equation}
The kinematic and causal factors depend only on proper-time differences, while $\sum_iD_i=0$. It is therefore natural to remove this redundant direction and work in the $(n-1)$-dimensional reduced proper-time space
\begin{equation}
    V_n
    :=
    \mathbb R^n/\mathbb R(1,\ldots,1)
    \simeq \mathbb R^{n-1}\,,
\label{eq:reduced-proper-time-space}
\end{equation}
which describes the $n-1$ independent proper-time differences. Two neighbouring regions meet when two proper times become equal, along the hyperplanes
\begin{equation}
    H_{ij}:=\{\tau_i=\tau_j\},
    \qquad 1\leq i<j\leq n .
\end{equation}
Together these hyperplanes form the \emph{braid arrangement}~\cite{postnikov:2007}.  They divide $V_n$ into $n!$ regions, one for each possible total ordering of the proper times. For a permutation $\rho\in S_n$, the closure of the corresponding region is
\begin{equation}
    \{
    \boldsymbol{\tau}\in V_n:
    \tau_{\rho(1)}
    \leq\cdots\leq
    \tau_{\rho(n)}
    \}\,,
\label{eq:maximal-braid-cone}
\end{equation}
with $\boldsymbol{\tau}=(\tau_1,\cdots,\tau_n)$. The collection of these maximal cones together with all of their lower-dimensional boundary cones is the \emph{braid fan}
$\mathcal B_n$ \cite{postnikov:2007}. For example, when $n=3$, the quotient removes the direction
$(1,1,1)$, leaving a two-dimensional plane.  The three equations $\tau_1=\tau_2$, $\tau_1=\tau_3$, and $\tau_2=\tau_3$ become three lines through the origin, which divide the plane into the six possible total orderings of three proper times. $\mathcal{B}_3$ is shown visually below, with the maximal cone for the permutation $(123)$ highlighted in orange:
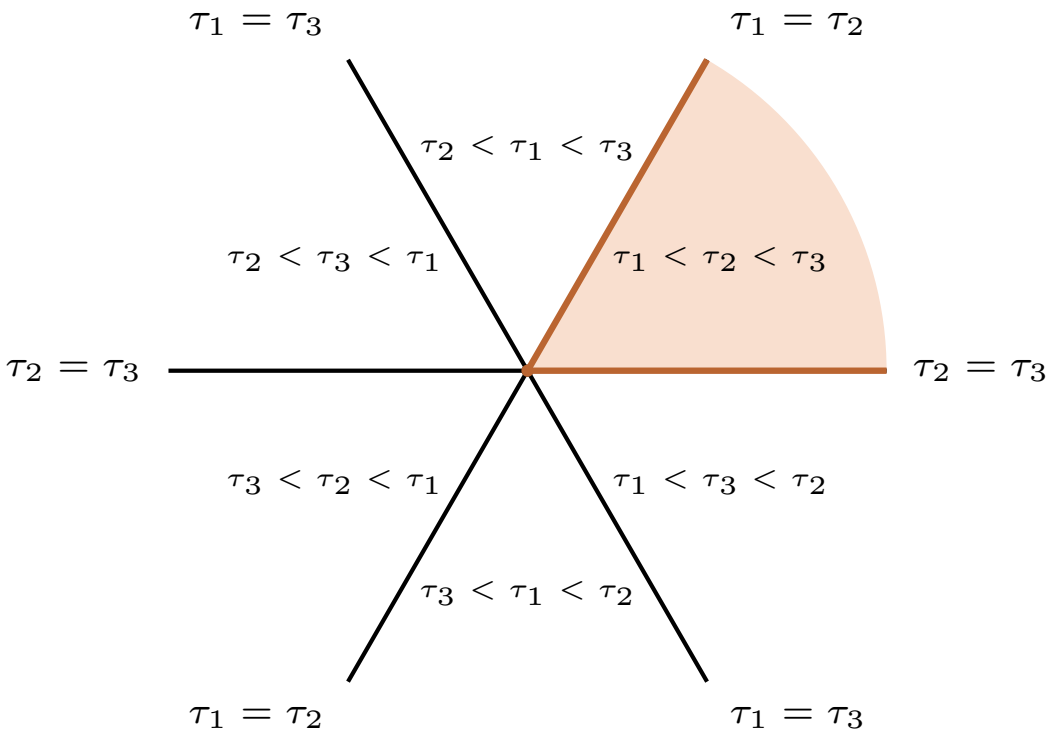
\begin{center}
\begin{tikzpicture}[scale=.95]
  \fill[highlight!25] (0,0)--(0:2.5) arc[start angle=0,end angle=60,radius=2.5]--cycle;
  \braidfanbase
  \draw[very thick,highlight!80!black] (0,0)--(0:2.5);
  \draw[very thick,highlight!80!black] (0,0)--(60:2.5);
\filldraw[highlight!80!black] (0,0) circle (1pt);
\end{tikzpicture}
\end{center}

A directed tree does not in general fix a total ordering of all proper
times.  Instead, every directed path
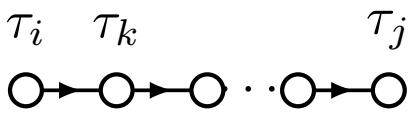
\begin{equation}
    \begin{tikzpicture}[baseline={([yshift=-2ex]current bounding box.center)}, thick,scale=1]
        
        \draw[massive, causArrow] (0,0) -- (0.6,0);
        \draw[massive, causArrow] (0.6,0) -- (1.2,0);

        \node at (1.5,0) {$\cdots$};

        \draw[massive, causArrow] (1.8,0) -- (2.4,0);

        \draw[fill=white] (0,0) circle(3pt);
        \draw[fill=white] (0.6,0) circle(3pt);
        \draw[fill=white] (1.2,0) circle(3pt);
        \draw[fill=white] (1.8,0) circle(3pt);
        \draw[fill=white] (2.4,0) circle(3pt);

        \node[yshift=0.4cm] at (0,0) {$\tau_i$};
        \node[yshift=0.4cm] at (0.6,0) {$\tau_k$};
        \node[yshift=0.4cm] at (2.4,0) {$\tau_j$};
    \end{tikzpicture}
\end{equation}
requires $\tau_i\leq\tau_j$.  The relations generated in this way define a partial order $P_g$ on the vertices of the tree. We write $i\leq_{P_g}j$ if $i=j$ or if there is a directed path from $i$ to $j$. Geometrically, these relations select the region
\begin{equation}
    C_g
    :=
    \{
    \boldsymbol{\tau}\in V_n:
    \tau_i\leq\tau_j
    \text{ whenever }i\leq_{P_g}j
    \}.
\label{eq:causal-cone}
\end{equation}
For a fixed orientation $g$, $C_g$ is the closure of the proper-time region selected by $\Theta_g(\tau)$; we call it the \emph{causal cone} of $g$. It is a union of cones of the braid fan corresponding to the total orderings compatible with $P_g$. Such total orderings are called \emph{linear extensions}; we denote their set by $\mathrm{LE}(P_g)$.

The lower-dimensional cones of the braid fan arise when some proper times coincide. They are naturally labelled by ordered partitions
\begin{equation}
    \pi=B_1|\cdots|B_r,
\end{equation}
where each block $B_a$ contains the labels of vertices with equal proper time, and the order of the blocks specifies the ordering of their proper times,
\begin{equation}
\begin{aligned}
    \tau_i=\tau_j &\qquad (i,j\in B_a),\\
    \tau_i<\tau_j &\qquad (i\in B_a,\ j\in B_b,\ a<b).
\end{aligned}
\end{equation}
For example, the ordered partition $13|2$ corresponds to $\tau_1=\tau_3<\tau_2$.

For a directed tree $g$, we are interested in ordered partitions that respect its causal relations. An ordered partition is compatible with the partial order $P_g$ if
\begin{equation}
    i\leq_{P_g}j
    \quad\Longrightarrow\quad
    i\in B_a,\ j\in B_b,\qquad a\leq b.
    \label{eq:compatability}
\end{equation}
Geometrically, each ordered partition labels a closed cone of the braid fan,
\begin{equation}
\begin{aligned}
    \sigma_\pi := \{\boldsymbol{\tau}\in V_n:\;&
    \tau_i=\tau_j && (i,j\in B_a),\\
    &\tau_i\leq\tau_j
    && (i\in B_a,\ j\in B_b,\ a<b)\}.
\end{aligned}
\end{equation}
Each of the $r$ blocks carries an independent proper-time
variable, and removing their common translation gives
\begin{equation}
    \dim\sigma_\pi=r-1.
\end{equation}
For $n=3$, one block therefore labels the origin, two blocks label a ray, and three blocks label a maximal cone.

The compatibility condition~\eqref{eq:compatability} is precisely the requirement that the corresponding cone lies within the causal cone,
\begin{equation}
    \pi\ \text{compatible with }P_g
    \quad\Longleftrightarrow\quad
    \sigma_\pi\subseteq C_g.
\end{equation}

Our aim is now to determine the Murua coefficient directly from the geometry of the causal region, without explicitly enumerating the total orderings compatible with the tree. To this end, we introduce the order polynomial $\Omega_{P_g}(m)$~\cite{Stanley:1986,Stanley_2011}. It counts the number of lists $(\tau_1,\ldots,\tau_n)$ with integer entries between $1$ and $m$ that satisfy the causal relations imposed by the tree.

For example, consider the three-vertex chain with $\tau_1\leq\tau_2\leq\tau_3$. There are $m$ assignments in which all three proper times coincide. If exactly two distinct values are used, there are two possible ordered partitions, $1|23$ and $12|3$, each admitting $\binom{m}{2}$ assignments. Finally, there are $\binom{m}{3}$ assignments with three distinct proper times. Hence,
\begin{equation}
    \Omega_{P_g}(m)
    =m+2\binom{m}{2}+\binom{m}{3}.
\end{equation}
For the three-vertex fork with $\tau_1,\tau_3\leq\tau_2$, there are instead three compatible ordered partitions into two blocks and two into three blocks, giving
\begin{equation}
    \Omega_{P_g}(m)
    =m+3\binom{m}{2}+2\binom{m}{3}.
\end{equation}
More generally, an assignment with exactly $r$ distinct proper-time values defines a compatible ordered partition $\pi=B_1|\cdots|B_r$. For a given partition, there are $\binom{m}{r}$ ways of choosing these values. Since each compatible partition labels a cone $\sigma_\pi\subseteq C_g$ of dimension $r-1$, we can write the order polynomial as a sum over the cones contained in the causal region,
\begin{equation}
    \Omega_{P_g}(m)
    =
    \sum_{\sigma_\pi\subseteq C_g}
    \binom{m}{\dim\sigma_\pi+1}\,.
    \label{eq:order-poly-cones}
\end{equation}
The Murua coefficient in our convention is given by the coefficient of the linear term in the order polynomial
\footnote{The weak and strict order polynomials are related by
$\Omega_P(m)=(-1)^n\overline{\Omega}_P(-m)$~\cite{Stanley_2011}, so their linear coefficients differ by a factor of $(-1)^{n-1}$.}~\cite{WrightZhao2003,Guo:2026hyi},
\begin{equation}
    \omega(g)=\Omega'_{P_g}(0).
\end{equation}
Using
\begin{equation}
    \left.
    \frac{d}{dm}\binom{m}{r}
    \right|_{m=0}
    =
    \frac{(-1)^{r-1}}{r},
\end{equation}
we obtain the geometric expression for the Murua coefficient,
\begin{equation}
    \boxed{
    \omega(g)
    =
    \sum_{\sigma_\pi\subseteq C_g}
    \frac{(-1)^{\dim\sigma_\pi}}
         {\dim\sigma_\pi+1}
    \,.}
    \label{eq:GeometricMurua}
\end{equation}
Equivalently, denoting by $f_k(C_g)$ the number of $k$-dimensional cones of the braid fan contained in $C_g$, we have
\begin{equation}
    \boxed{
    \omega(g)
    =
    \sum_{k=0}^{n-1}
    \frac{(-1)^k}{k+1}f_k(C_g)\,.}
    \label{eq:GeometricMuruawithf}
\end{equation}
The computation of the Murua coefficient is thus reduced to counting the cones of each dimension contained in the causal region. The weight associated with each cone depends only on its dimension and is independent of the directed tree. The origin contributes a weight of $1$, each ray a weight of $-1/2$, each two-dimensional cone a weight of $1/3$, and so on. The formula provides a geometric interpretation of the ordered-partition structures appearing in~\cite{Guo:2026hyi}, identifying the universal block-dependent weights with weights assigned to the cones of the braid fan. Explicit examples for trees on three vertices are given in Section~\ref{sec:examples}.

\subsection{Geometric interpretation of Murua identities}
The braid-cone picture also provides a geometric interpretation of
several identities satisfied by the Murua coefficients. We begin with the contraction rule. Consider two directed trees $g_+$ and $g_-$ which differ only by the orientation of a single edge $e=\{i,j\}$. Their causal cones impose opposite inequalities on the two proper times, $\tau_i\leq\tau_j$ and $\tau_j\leq\tau_i$, so their intersection lies on the boundary $\tau_i=\tau_j$. On this boundary the two vertices are indistinguishable in the proper-time ordering, precisely as in the graph obtained by contracting $e$. Hence
\begin{equation}
    C_{g_+}\cap C_{g_-}=C_{g/e}\,,
\end{equation}
where $g/e$ denotes the graph obtained by contracting $e$, and its causal cone is identified with a cone in the hyperplane $\tau_i=\tau_j$.

The geometric expression for the Murua coefficient of $g/e$ then becomes a sum over the braid cones common to the two causal regions,
\begin{equation}
    \omega(g/e)
    =
    \sum_{\sigma_\pi\subseteq C_{g_+}\cap \,C_{g_-}}
    \frac{(-1)^{\dim\sigma_\pi}}
         {\dim\sigma_\pi+1}.
\end{equation}
The usual contraction rule~\cite{Kim:2024svw},
\begin{equation}
    \omega(g_+)+\omega(g_-)=\omega(g/e),
\end{equation}
can therefore be expressed geometrically as
\begin{equation}
    \omega(g_+)+\omega(g_-)
    =
    \sum_{\sigma_\pi\subseteq C_{g_+}\cap \,C_{g_-}}
    \frac{(-1)^{\dim\sigma_\pi}}
         {\dim\sigma_\pi+1}.
\end{equation}
Thus, the sum of the Murua coefficients of the two orientations is precisely the geometric weight of the intersection of their causal cones. A proof of the contraction rule using order polynomials is given in Appendix~\ref{app:contraction}.

The sum rule for Murua coefficients also follows naturally from this geometric picture. Repeated application of the contraction rule replaces the sum over orientations by successive intersections of causal cones, reducing the dimension by one at each contraction. After contracting all $n-1$ edges, only the origin of the braid fan remains, whose geometric weight is unity. Hence,
\begin{equation}
\label{eq:Muruasumrule}
    \sum_{g\in A(\hat g)}\omega(g)=1\,.
\end{equation}

For $n>1$, the identity derived in~\cite{Brandhuber:2026dkd} also admits a geometric interpretation,
\begin{equation}
    \sum_{g\in A(\hat g)}
    (-1)^{s(g_0,g)}f_{n-1}(C_g)\,\omega(g)=0\,.
\end{equation}
Here $f_{n-1}(C_g)$ counts the maximal cones of the braid fan contained in $C_g$, or equivalently the linear extensions of $P_g$. Each maximal cone belongs to precisely one causal cone $C_g$ associated with an orientation $g$ of $\hat g$. Assigning the signed Murua coefficient $(-1)^{s(g_0,g)}\omega(g)$ to each maximal cone, the identity states that the total weight over the braid fan vanishes.

\subsection{Algebraic interpretation}
In previous work~\cite{Brandhuber:2026dkd},
the Murua-weighted sum over total proper-time orderings was identified with the adjoint first Eulerian idempotent in the algebra of permutations~\cite{reutenauer2003free}, allowing us to reconstruct the Murua coefficients of general directed trees from their linear extensions. Here the braid-fan geometry also involves ordered partitions, which account for the lower-dimensional cones. The corresponding algebraic structure is provided by the Tits algebra of the braid arrangement
\cite{AguiarMahajan2013}.

Let $e_\pi$ denote the basis element associated with the ordered partition $\pi=B_1|\cdots|B_r$. Multiplication from the right by another basis element subdivides each block of $\pi$ according to the ordering specified by the second partition, while preserving the ordering between the original blocks. For example,
\begin{equation}
    e_{13|2}e_{12|3}=e_{1|3|2}.
\end{equation}
In terms of proper times, the first partition imposes $\tau_1=\tau_3<\tau_2$, while multiplication by $e_{12|3}$ resolves the equality between $\tau_1$ and $\tau_3$, giving $\tau_1<\tau_3<\tau_2$.

Recall that there are $\binom{m}{\dim\sigma_\pi+1}$ ways of assigning the vertices to $m$ proper-time levels that give rise to the ordered partition $\pi$. Collecting all such assignments into a single algebra-valued polynomial gives the Adams element~\cite{Bastidas_2021},
\begin{equation}
    \alpha_m =
    \sum_\pi
    \binom{m}{\dim\sigma_\pi+1} e_\pi .
\end{equation}
Expanding the binomial coefficients and collecting powers of $m$, we may equivalently write
\begin{equation}
    \alpha_m = \sum_{r=1}^n m^r E^{(r)}.
\end{equation}
The multiplicative property $\alpha_m\alpha_k=\alpha_{mk}$ implies, upon comparing coefficients of $m^rk^s$, that the coefficients $E^{(r)}$ are mutually orthogonal idempotents, $E^{(r)}E^{(s)}=\delta_{rs}E^{(r)}$. These are known as the Eulerian idempotents. In particular, the coefficient of $m$ is the first Eulerian idempotent
\cite{AguiarMahajan2013},
\begin{equation}
    E^{(1)} =
    \left.\frac{d\alpha_m}{dm}\right|_{m=0}
    =
    \sum_\pi
    \frac{(-1)^{\dim\sigma_\pi}}{\dim\sigma_\pi+1}
    e_\pi .
\end{equation}
For a directed tree $g$, causality restricts the ordered partitions to those with $\sigma_\pi\subseteq C_g$. Summing the coefficients of the first Eulerian idempotent associated with these cones precisely reproduces the geometric Murua formula~\eqref{eq:GeometricMurua}.

\section{Kinematics: the weighted permutohedron}
\label{sec:kinematics}
\subsection{The permutohedron and its normal fan}
The braid fan arises naturally as the normal fan of a polytope known as the permutohedron. To construct it, begin with a point
\begin{equation}
    a=(1,\ldots,n)\,,
\end{equation}
and form all $n!$ points obtained by permuting its coordinates.  Their convex hull,
\begin{equation}
    \Pi_n
    :=
    \operatorname{conv}
    \{
    (\rho(1),\ldots,\rho(n)):
    \rho\in S_n
    \},
\end{equation}
is the \emph{permutohedron}. All of these vertices lie in the hyperplane
\begin{equation}
    x_1+\cdots+x_n
    =
    \frac{n(n+1)}{2},
\end{equation}
so $\Pi_n$ is $(n-1)$-dimensional, just like the reduced proper-time space $V_n$.

Each face of a polytope determines a set of outward directions. For a face $F$ of a polytope $P$, its normal cone consists of the vectors $y$ for which the linear function $y\cdot x$ is maximised on all points $x$ of $F$. The collection of these normal cones forms the \emph{normal fan} of $P$.

\begin{figure}[t]
\centering
\begin{tikzpicture}[scale=0.9, thick, >=Latex]

\colorlet{permfill}{fanblue!18}
\colorlet{permorigin}{fanblue!70!black}
\colorlet{vertexcol}{highlight!90!black}
\colorlet{conecol}{highlight!55}
\colorlet{edgecol}{fangreen!80!black}

    \coordinate (O) at (0,0);

    \coordinate (A) at (120:2);   
    \coordinate (B) at (60:2);    
    \coordinate (C) at (0:2);     
    \coordinate (D) at (300:2);   
    \coordinate (E) at (240:2);   
    \coordinate (F) at (180:2);   

    \fill[permfill]
        (A)--(B)--(C)--(D)--(E)--(F)--cycle;

    \draw[black]
        (A)--(B)--(C)--(D)--(E)--(F)--cycle;

    \fill[conecol,opacity=0.55]
        (O) -- (90:2.35) -- (150:2.35) -- cycle;

    \draw[edgecol,line width=1.5pt]
        (D)--(E);

    \fill[vertexcol] (A) circle (2.2pt);

    \foreach \P in {B,C,D,E,F}{
        \fill[black] (\P) circle (1.7pt);
    }

    \draw[black,->] (O) -- (150:2.45);
    \draw[black,->] (O) -- (90:2.45);
    \draw[black,->] (O) -- (30:2.45);
    \draw[black,->] (O) -- (-30:2.45);

    \draw[edgecol,->,line width=1.3pt]
        (O) -- (-90:2.45);

    \draw[black,->] (O) -- (-150:2.45);

    \fill[permorigin] (O) circle (2.4pt);

    \node[above left=1pt]  at (A) {\small $123$};
    \node[above right=1pt] at (B) {\small $132$};
    \node[right=2pt]       at (C) {\small $312$};
    \node[below right=1pt] at (D) {\small $321$};
    \node[below left=1pt]  at (E) {\small $231$};
    \node[left=2pt]        at (F) {\small $213$};

    %

    \node[font=\scriptsize]
        at (120:2.82)
        {$\tau_1<\tau_2<\tau_3$};

    \node[font=\scriptsize]
        at (60:2.82)
        {$\tau_1<\tau_3<\tau_2$};

    \node[font=\scriptsize]
        at (10:3.00)
        {$\tau_3<\tau_1<\tau_2$};

    \node[font=\scriptsize]
        at (-60:2.82)
        {$\tau_3<\tau_2<\tau_1$};

    \node[font=\scriptsize]
        at (-120:2.82)
        {$\tau_2<\tau_3<\tau_1$};

    \node[font=\scriptsize]
        at (170:3.00)
        {$\tau_2<\tau_1<\tau_3$};

\end{tikzpicture}

\caption{The permutohedron $\Pi_3$ overlaid with its normal fan, the braid fan  $\mathcal B_3$. The orange vertex labelled $123$ is dual to the two-dimensional region corresponding to $\tau_1<\tau_2<\tau_3$. The highlighted green edge is dual to the green ray, while the full permutohedron is dual to the origin.}
\label{fig:Pi3-overlap-fan}
\end{figure}
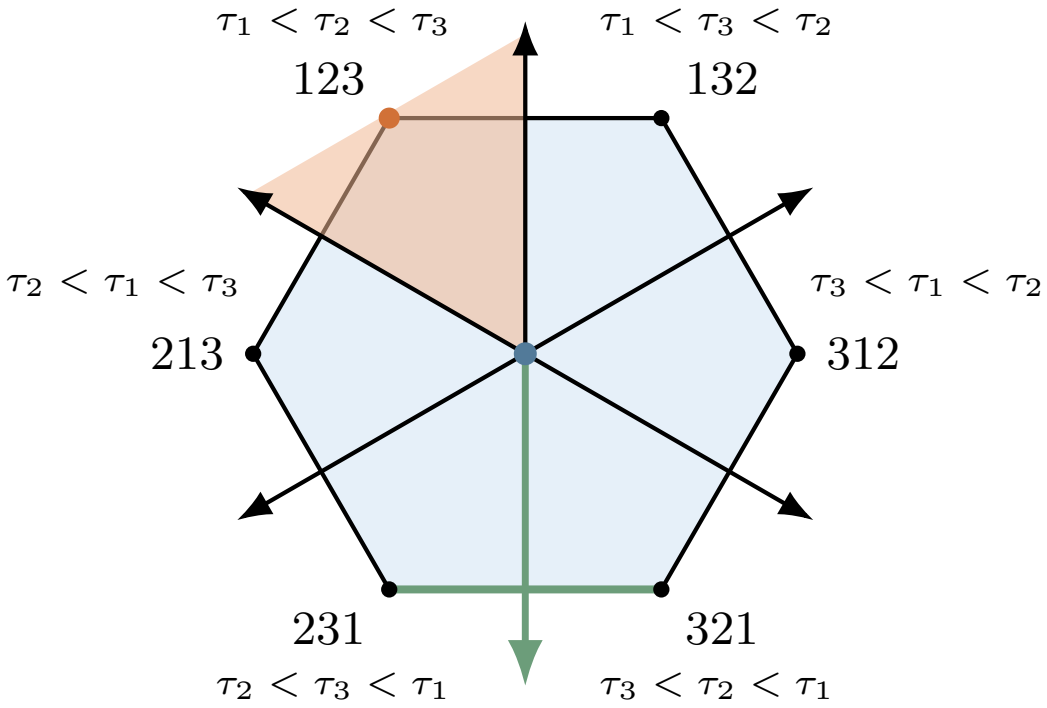

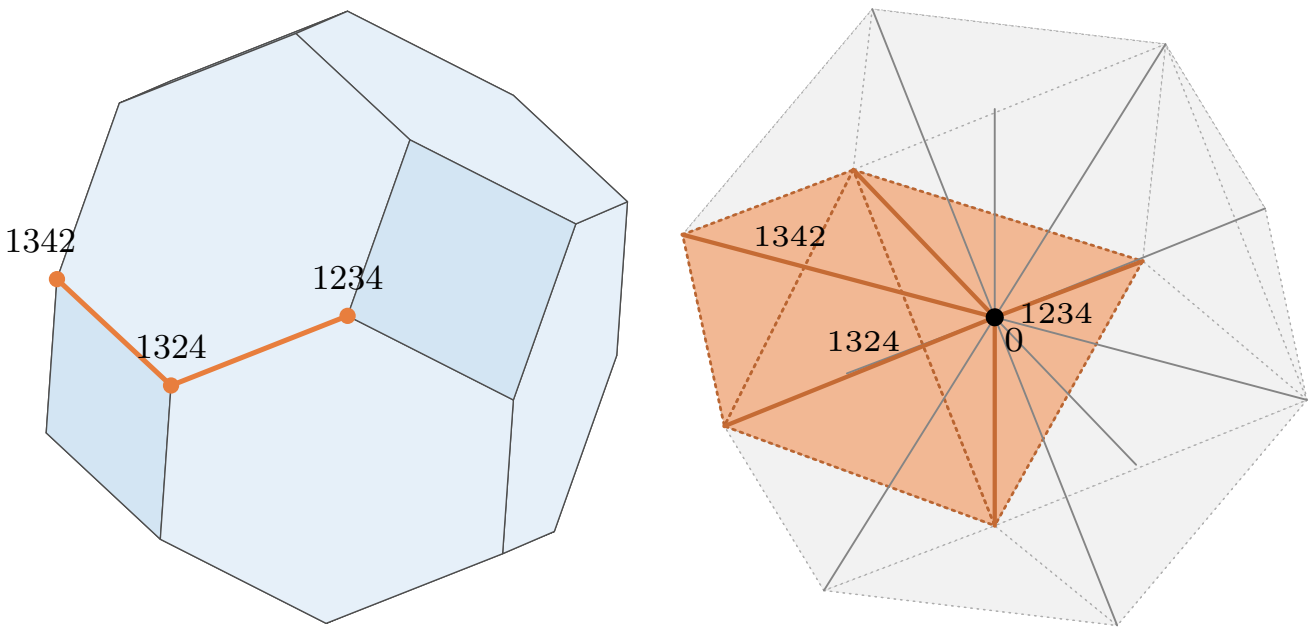
\begin{figure}[t]
    \centering

    \makebox[\linewidth][c]{%
    \begin{minipage}[c]{0.48\linewidth}
        \centering

        \resizebox{\linewidth}{!}{%
        \begin{tikzpicture}[line cap=round,line join=round,font=\sffamily]

        \coordinate (P1234) at (-3.1525,0.0131);
        \coordinate (P1243) at (-2.5861,1.6102);
        \coordinate (P1324) at (-4.7544,-0.6188);
        \coordinate (P1342) at (-5.7898,0.3464);
        \coordinate (P1423) at (-3.6215,2.5754);
        \coordinate (P1432) at (-5.2234,1.9435);
        \coordinate (P2134) at (-1.6481,-0.7502);
        \coordinate (P2143) at (-1.0817,0.8469);
        \coordinate (P2314) at (-1.7456,-2.1454);
        \coordinate (P2341) at (-1.2766,-1.9435);
        \coordinate (P2413) at (-0.6127,1.0488);
        \coordinate (P2431) at (-0.7102,-0.3464);
        \coordinate (P3124) at (-4.8519,-2.0140);
        \coordinate (P3142) at (-5.8873,-1.0488);
        \coordinate (P3214) at (-3.3475,-2.7773);
        \coordinate (P3241) at (-2.8785,-2.5754);
        \coordinate (P3412) at (-5.4183,-0.8469);
        \coordinate (P3421) at (-3.9139,-1.6102);
        \coordinate (P4123) at (-3.1525,2.7773);
        \coordinate (P4132) at (-4.7544,2.1454);
        \coordinate (P4213) at (-1.6481,2.0140);
        \coordinate (P4231) at (-1.7456,0.6188);
        \coordinate (P4312) at (-4.8519,0.7502);
        \coordinate (P4321) at (-3.3475,-0.0131);

        \filldraw[fill=fanblue!32,draw=black!70,line width=0.35pt]
            (P3412) -- (P4312) -- (P4321) -- (P3421) -- cycle;

        \filldraw[fill=fanblue!18,draw=black!70,line width=0.35pt]
            (P4231) -- (P2431) -- (P2341) -- (P3241) --
            (P3421) -- (P4321) -- cycle;

        \filldraw[fill=fanblue!18,draw=black!70,line width=0.35pt]
            (P4123) -- (P4132) -- (P4312) -- (P4321) --
            (P4231) -- (P4213) -- cycle;

        \filldraw[fill=fanblue!32,draw=black!70,line width=0.35pt]
            (P2413) -- (P4213) -- (P4231) -- (P2431) -- cycle;

        \filldraw[fill=fanblue!18,draw=black!70,line width=0.35pt]
            (P3124) -- (P3142) -- (P3412) -- (P3421) --
            (P3241) -- (P3214) -- cycle;

        \filldraw[fill=fanblue!18,draw=black!70,line width=0.35pt]
            (P3412) -- (P3142) -- (P1342) -- (P1432) --
            (P4132) -- (P4312) -- cycle;

        \filldraw[fill=fanblue!32,draw=black!70,line width=0.35pt]
            (P3214) -- (P3241) -- (P2341) -- (P2314) -- cycle;

        \filldraw[fill=fanblue!32,draw=black!70,line width=0.35pt]
            (P4123) -- (P4132) -- (P1432) -- (P1423) -- cycle;

        \filldraw[fill=fanblue!18,draw=black!70,line width=0.35pt]
            (P2134) -- (P2143) -- (P2413) -- (P2431) --
            (P2341) -- (P2314) -- cycle;

        \filldraw[fill=fanblue!18,draw=black!70,line width=0.35pt]
            (P1243) -- (P1423) -- (P4123) -- (P4213) --
            (P2413) -- (P2143) -- cycle;

        \filldraw[fill=fanblue!32,draw=black!70,line width=0.35pt]
            (P3142) -- (P3124) -- (P1324) -- (P1342) -- cycle;

        \filldraw[fill=fanblue!18,draw=black!70,line width=0.35pt]
            (P3124) -- (P1324) -- (P1234) -- (P2134) --
            (P2314) -- (P3214) -- cycle;

        \filldraw[fill=fanblue!18,draw=black!70,line width=0.35pt]
            (P1342) -- (P1324) -- (P1234) -- (P1243) --
            (P1423) -- (P1432) -- cycle;

        \filldraw[fill=fanblue!32,draw=black!70,line width=0.35pt]
            (P1243) -- (P1234) -- (P2134) -- (P2143) -- cycle;

        \draw[highlight,line width=1.3pt]
            (P1234) -- (P1324);

        \draw[highlight,line width=1.3pt]
            (P1324) -- (P1342);

        \fill[highlight] (P1234) circle (2.1pt);
        \node[font=\small,inner sep=1pt]
            at ($(P1234)+(0.00,0.35)$) {1234};

        \fill[highlight] (P1324) circle (2.1pt);
        \node[font=\small,inner sep=1pt]
            at ($(P1324)+(0.00,0.35)$) {1324};

        \fill[highlight] (P1342) circle (2.1pt);
        \node[font=\small,inner sep=1pt]
            at ($(P1342)+(-0.15,0.35)$) {1342};

        \end{tikzpicture}%
        }

        \vspace{1mm}
        \small (a) $\Pi_4$
    \end{minipage}%
    \hfill
    \begin{minipage}[c]{0.48\linewidth}
        \centering

        \resizebox{\linewidth}{!}{%
        \begin{tikzpicture}[line cap=round,line join=round,font=\sffamily]

        \coordinate (R1)   at (2.2608,1.0318);
        \coordinate (R2)   at (5.4341,-0.5782);
        \coordinate (R3)   at (2.0551,-1.9112);
        \coordinate (R4)   at (3.2500,1.4577);
        \coordinate (R12)  at (4.2848,0.3928);
        \coordinate (R13)  at (1.3585,-0.7616);
        \coordinate (R14)  at (2.3933,2.1559);
        \coordinate (R23)  at (4.1067,-2.1559);
        \coordinate (R24)  at (5.1415,0.7616);
        \coordinate (R34)  at (2.2152,-0.3928);
        \coordinate (R123) at (3.2500,-1.4577);
        \coordinate (R124) at (4.4449,1.9112);
        \coordinate (R134) at (1.0659,0.5782);
        \coordinate (R234) at (4.2392,-1.0318);

        \coordinate (O) at (3.2500,0.0000);

        \begin{scope}[rotate around={-12:(O)}]


        \fill[fill=black!8]
            (R4) -- (R34) -- (R234) -- cycle;
        \draw[black!32,line width=0.28pt,densely dotted]
            (R4) -- (R34) -- (R234) -- cycle;

        \fill[fill=black!8]
            (R4) -- (R24) -- (R234) -- cycle;
        \draw[black!32,line width=0.28pt,densely dotted]
            (R4) -- (R24) -- (R234) -- cycle;

        \fill[fill=black!8]
            (R3) -- (R34) -- (R234) -- cycle;
        \draw[black!32,line width=0.28pt,densely dotted]
            (R3) -- (R34) -- (R234) -- cycle;

        \fill[fill=black!8]
            (R4) -- (R34) -- (R134) -- cycle;
        \draw[black!32,line width=0.28pt,densely dotted]
            (R4) -- (R34) -- (R134) -- cycle;

        \fill[fill=black!8]
            (R3) -- (R34) -- (R134) -- cycle;
        \draw[black!32,line width=0.28pt,densely dotted]
            (R3) -- (R34) -- (R134) -- cycle;

        \fill[fill=black!8]
            (R2) -- (R24) -- (R234) -- cycle;
        \draw[black!32,line width=0.28pt,densely dotted]
            (R2) -- (R24) -- (R234) -- cycle;

        \fill[fill=black!8]
            (R3) -- (R23) -- (R234) -- cycle;
        \draw[black!32,line width=0.28pt,densely dotted]
            (R3) -- (R23) -- (R234) -- cycle;

        \fill[fill=black!8]
            (R4) -- (R24) -- (R124) -- cycle;
        \draw[black!32,line width=0.28pt,densely dotted]
            (R4) -- (R24) -- (R124) -- cycle;

        \fill[fill=black!8]
            (R4) -- (R14) -- (R134) -- cycle;
        \draw[black!32,line width=0.28pt,densely dotted]
            (R4) -- (R14) -- (R134) -- cycle;

        \fill[fill=black!8]
            (R2) -- (R23) -- (R234) -- cycle;
        \draw[black!32,line width=0.28pt,densely dotted]
            (R2) -- (R23) -- (R234) -- cycle;

        \fill[fill=black!5]
            (R4) -- (R14) -- (R124) -- cycle;
        \draw[black!32,line width=0.28pt,densely dotted]
            (R4) -- (R14) -- (R124) -- cycle;

        \fill[fill=black!5]
            (R2) -- (R24) -- (R124) -- cycle;
        \draw[black!32,line width=0.28pt,densely dotted]
            (R2) -- (R24) -- (R124) -- cycle;

        \fill[fill=black!5]
            (R3) -- (R13) -- (R134) -- cycle;
        \draw[black!32,line width=0.28pt,densely dotted]
            (R3) -- (R13) -- (R134) -- cycle;

        \fill[fill=black!5]
            (R3) -- (R23) -- (R123) -- cycle;
        \draw[black!32,line width=0.28pt,densely dotted]
            (R3) -- (R23) -- (R123) -- cycle;

        \fill[fill=black!5]
            (R1) -- (R14) -- (R134) -- cycle;
        \draw[black!32,line width=0.28pt,densely dotted]
            (R1) -- (R14) -- (R134) -- cycle;

        \fill[fill=black!5]
            (R2) -- (R23) -- (R123) -- cycle;
        \draw[black!32,line width=0.28pt,densely dotted]
            (R2) -- (R23) -- (R123) -- cycle;

        \fill[fill=black!5]
            (R3) -- (R13) -- (R123) -- cycle;
        \draw[black!32,line width=0.28pt,densely dotted]
            (R3) -- (R13) -- (R123) -- cycle;

        \fill[fill=black!5]
            (R1) -- (R14) -- (R124) -- cycle;
        \draw[black!32,line width=0.28pt,densely dotted]
            (R1) -- (R14) -- (R124) -- cycle;


        \fill[fill=highlight!55]
            (R1) -- (R13) -- (R134) -- cycle;
        \draw[highlight!80!black,line width=0.55pt,densely dotted]
            (R1) -- (R13) -- (R134) -- cycle;

        \fill[fill=black!5]
            (R2) -- (R12) -- (R124) -- cycle;
        \draw[black!32,line width=0.28pt,densely dotted]
            (R2) -- (R12) -- (R124) -- cycle;

        \fill[fill=black!5]
            (R2) -- (R12) -- (R123) -- cycle;
        \draw[black!32,line width=0.28pt,densely dotted]
            (R2) -- (R12) -- (R123) -- cycle;

        \fill[fill=black!5]
            (R1) -- (R12) -- (R124) -- cycle;
        \draw[black!32,line width=0.28pt,densely dotted]
            (R1) -- (R12) -- (R124) -- cycle;

        \fill[fill=highlight!55]
            (R1) -- (R13) -- (R123) -- cycle;
        \draw[highlight!80!black,line width=0.55pt,densely dotted]
            (R1) -- (R13) -- (R123) -- cycle;

        \fill[fill=highlight!55]
            (R1) -- (R12) -- (R123) -- cycle;
        \draw[highlight!80!black,line width=0.55pt,densely dotted]
            (R1) -- (R12) -- (R123) -- cycle;


        \draw[black!48,line width=0.38pt] (O) -- (R1);
        \draw[black!48,line width=0.38pt] (O) -- (R2);
        \draw[black!48,line width=0.38pt] (O) -- (R3);
        \draw[black!48,line width=0.38pt] (O) -- (R4);

        \draw[black!48,line width=0.38pt] (O) -- (R12);
        \draw[black!48,line width=0.38pt] (O) -- (R13);
        \draw[black!48,line width=0.38pt] (O) -- (R14);
        \draw[black!48,line width=0.38pt] (O) -- (R23);
        \draw[black!48,line width=0.38pt] (O) -- (R24);
        \draw[black!48,line width=0.38pt] (O) -- (R34);

        \draw[black!48,line width=0.38pt] (O) -- (R123);
        \draw[black!48,line width=0.38pt] (O) -- (R124);
        \draw[black!48,line width=0.38pt] (O) -- (R134);
        \draw[black!48,line width=0.38pt] (O) -- (R234);


        \draw[highlight!85!black,line width=0.85pt]
            (O) -- (R1);

        \draw[highlight!85!black,line width=0.85pt]
            (O) -- (R12);

        \draw[highlight!85!black,line width=0.85pt]
            (O) -- (R13);

        \draw[highlight!85!black,line width=0.85pt]
            (O) -- (R123);

        \draw[highlight!85!black,line width=0.85pt]
            (O) -- (R134);


        \fill[black] (O) circle (1.8pt);

        \node[
            font=\scriptsize,
            anchor=north west,
            inner sep=0.5pt
        ] at ($(O)+(0.05,-0.04)$) {$0$};


        \node[
            font=\fontsize{6.5}{7}\selectfont,
            text=black,
            inner sep=0.2pt
        ] at (1.7306,0.2545) {1342};

        \node[
            font=\fontsize{6.5}{7}\selectfont,
            text=black,
            inner sep=0.2pt
        ] at (2.3858,-0.3562) {1324};

        \node[
            font=\fontsize{6.5}{7}\selectfont,
            text=black,
            inner sep=0.2pt
        ] at (3.6650,0.1150) {1234};



        \end{scope}

        \end{tikzpicture}%
        }

        \vspace{1mm}
        \small (b) $\mathcal B_4=\mathcal N(\Pi_4)$
    \end{minipage}%
    }

    \caption{The permutohedron $\Pi_4$ and its normal fan, the braid fan
    $\mathcal B_4$. Left: the vertices labelled by the permutations
    $1234$, $1324$, and $1342$ are highlighted in orange. Right: the corresponding
    maximal cones are highlighted in the same colour; together they form the causal cone
    $C_g$ associated with the partial order $1<2$ and $1<3<4$.}
    \label{fig:permbraidfan}

\end{figure}

For the permutohedron, these normal cones are exactly the cones of the braid fan.  In particular, each vertex of $\Pi_n$ has a maximal normal cone corresponding to one total ordering of the coordinates.  Thus the (reduced%
\footnote{Here ``reduced'' simply means that the trivial direction $(1,\ldots,1)$, normal to the affine hyperplane containing $\Pi_n$, has been quotiented out, leaving an $(n-1)$-dimensional fan.}) normal fan of the permutohedron is $\mathcal B_n$ \cite{postnikov:2007}. Figure~\ref{fig:Pi3-overlap-fan} illustrates this
relationship by overlaying $\Pi_3$ and its normal fan $\mathcal{B}_3$, while Figure~\ref{fig:permbraidfan} shows the corresponding construction for $\Pi_4$ and $\mathcal{B}_4$.

\subsection{Geometric construction of the kinematic factors}

We now seek a geometric construction that reproduces
the kinematic factor associated with each spanning tree, as well as their sum. To this end, it is useful to realise the permutohedron as a graphical zonotope. A \emph{zonotope} is a polytope obtained as a Minkowski sum of line segments, namely the set of all possible sums formed by choosing one point from each segment. Given a graph $G$ on $n$ vertices, let $E(G)$ denote its edge set. Let $e_1,\ldots,e_n$ denote the standard basis vectors of $\mathbb R^n$. To each edge $\{i,j\}\in E(G)$, with $i<j$, associate the line segment
\begin{equation}
    [0,e_i-e_j]
    :=
    \{t(e_i-e_j):0\leq t\leq1\}.
\end{equation}
The Minkowski sum
\begin{equation}
    Z_G
    :=
    \sum_{\substack{\{i,j\}\in E(G)\\ i<j}}
    [0,e_i-e_j]
\end{equation}
defines the graphical zonotope of $G$~\cite{postnikov2005permutohedraassociahedra}. For the complete graph $G=K_n$, this construction gives, up to translation, the standard permutohedron:
\begin{equation}
    Z_{K_n}\simeq \Pi_n\,.
\end{equation}

The kinematic factors in the Magnus amplitude naturally associate a weight with each edge.  We therefore scale the segment associated with $\{i,j\}$ by a positive parameter $w_{ij}$ and define
\begin{equation}
    \Pi_n(w)=Z_{K_n}(w)
    :=
    \sum_{i<j}
    [0,w_{ij}(e_i-e_j)].
\end{equation}
We will refer to this edge-weighted graphical zonotope as the
\emph{weighted permutohedron}~\cite{postnikov2005permutohedraassociahedra}, and will later identify these weights with the kinematic factors $c_{ij}\tau_{ij}$ in \eqref{eq:classical-schwinger}.

Changing a positive weight $w_{ij}$ changes only the length of the corresponding generator, not its direction. The hyperplanes defining the normal fan remain unchanged, so the normal fan of the weighted permutohedron is the braid fan:
\begin{equation}
    \mathcal N(\Pi_{n}(w))
    =
    \mathcal B_n .
\end{equation}
The kinematic weights thus deform the permutohedron without changing its causal structure.

The geometric Murua formula~\eqref{eq:GeometricMurua} can also be understood as a weighted sum over faces of the permutohedron. A face $F$ of codimension $k=(n-1)-\dim F$ has a $k$-dimensional normal cone and contributes a weight $(-1)^k/(k+1)$ whenever this normal cone is contained in the causal region.

While the faces of the permutohedron encode the Murua coefficients, its volume has a complementary combinatorial interpretation. A graphical zonotope can be tiled by parallelotopes%
\footnote{higher-dimensional analogues of parallelograms}
generated by linearly independent sets of edge vectors~\cite{postnikov2005permutohedraassociahedra}. Linear independence of the edge vectors is equivalent to the absence of cycles. For a connected graph on $n$ vertices, each $(n-1)$-dimensional parallelotope is therefore associated with a spanning tree.

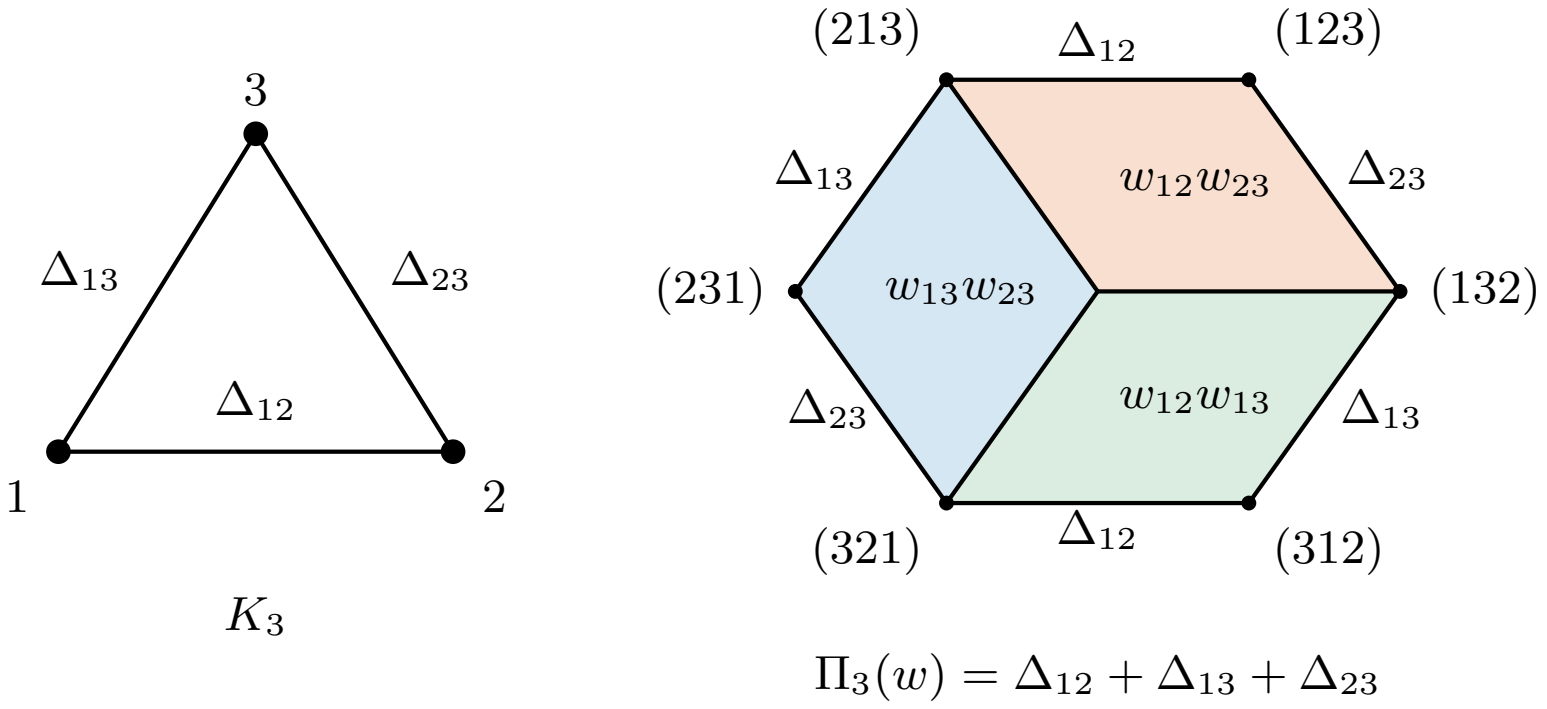
\begin{figure*}[t]
\centering

\begin{tikzpicture}[scale=1.45, thick, baseline=(current bounding box.center)]
    \coordinate (1) at (0,0);
    \coordinate (2) at (1.8,0);
    \coordinate (3) at (0.9,1.45);

    \draw (1)--(2)--(3)--cycle;

    \fill (1) circle(1.6pt);
    \fill (2) circle(1.6pt);
    \fill (3) circle(1.6pt);

    \node[below left=2pt]  at (1) {$1$};
    \node[below right=2pt] at (2) {$2$};
    \node[above=2pt]       at (3) {$3$};

    \node[inner sep=1pt] at ($(1)!0.5!(2)+(0,0.23)$) {$\Delta_{12}$};
    \node[inner sep=1pt] at ($(1)!0.5!(3)+(-0.35,0.1)$) {$\Delta_{13}$};
    \node[inner sep=1pt] at ($(2)!0.5!(3)+(0.35,0.1)$) {$\Delta_{23}$};

    \node at (0.9,-0.75) {$K_3$};
\end{tikzpicture}
\qquad
\begin{tikzpicture}[scale=1.0, thick, baseline=(current bounding box.center)]

    \coordinate (A) at (-2,0);      
    \coordinate (B) at (-1,1.4);    
    \coordinate (C) at ( 1,1.4);    
    \coordinate (D) at ( 2,0);      
    \coordinate (E) at ( 1,-1.4);   
    \coordinate (F) at (-1,-1.4);   
    \coordinate (O) at (0,0);       

\fill[fanblue!30]   (A)--(B)--(O)--(F)--cycle;
\fill[highlight!25] (B)--(C)--(D)--(O)--cycle;
\fill[fangreen!30]  (O)--(D)--(E)--(F)--cycle;

    \draw[thick] (A)--(B)--(C)--(D)--(E)--(F)--cycle;

    \draw[thick] (B)--(O);
    \draw[thick] (O)--(D);
    \draw[thick] (F)--(O);

    \foreach \p in {A,B,C,D,E,F}
        \fill (\p) circle(1.4pt);

    \node[left=2pt]         at (A) {$(231)$};
    \node[above left=1pt]   at (B) {$(213)$};
    \node[above right=1pt]  at (C) {$(123)$};
    \node[right=2pt]        at (D) {$(132)$};
    \node[below right=1pt]  at (E) {$(312)$};
    \node[below left=1pt]   at (F) {$(321)$};

    \node[inner sep=1pt] at ($(B)!0.5!(C)+(0,0.25)$) {$\Delta_{12}$};
    \node[inner sep=1pt] at ($(E)!0.5!(F)+(0,-0.18)$) {$\Delta_{12}$};

    \node[inner sep=1pt] at ($(A)!0.5!(B)+(-0.37,0.1)$) {$\Delta_{13}$};
    \node[inner sep=1pt] at ($(D)!0.5!(E)+(0.38,-0.08)$) {$\Delta_{13}$};

    \node[inner sep=1pt] at ($(C)!0.5!(D)+(0.42,0.1)$) {$\Delta_{23}$};
    \node[inner sep=1pt] at ($(F)!0.5!(A)+(-0.28,-0.08)$) {$\Delta_{23}$};

    \node at (-0.9,0) {$w_{13}w_{23}$};
    \node at (0.65,0.72) {$w_{12}w_{23}$};
    \node at (0.65,-0.72) {$w_{12}w_{13}$};

    \node at (0,-2.55) {$\Pi_3(w)=\Delta_{12}+\Delta_{13}+\Delta_{23}$};
\end{tikzpicture}

\caption{Left: the complete graph $K_3$, whose edges determine the generating segments $\Delta_{ij}=[0,w_{ij}(e_i-e_j)]$. Right: the weighted permutohedron $\Pi_3(w)$ as the Minkowski sum $\Delta_{12}+\Delta_{13}+\Delta_{23}$, tiled by three parallelograms corresponding to the three spanning trees of $K_3$. The label inside each parallelogram gives its normalised area.}
\label{fig:K3-Pi3-tiling}
\end{figure*}

For $K_3$, let
\begin{equation}
\Delta_{ij}:=[0,w_{ij}(e_i-e_j)]\,
\end{equation}
denote the line segment associated with the edge $\{i,j\}$. Then the weighted permutohedron is the Minkowski sum
\begin{equation}
\Pi_3(w)=\Delta_{12}+\Delta_{13}+\Delta_{23}.
\end{equation}
It admits a tiling into three parallelograms, one for each spanning tree of $K_3$, as shown in Figure~\ref{fig:K3-Pi3-tiling}.  Their normalised areas are respectively $w_{12}w_{13}$, $w_{12}w_{23}$ and $w_{13}w_{23}$.

For the weighted complete graph this gives
\begin{equation}
    \boxed{
    \operatorname{Vol} \Pi_{n}(w)
    =
    \sum_{\hat g\in\operatorname{ST}(K_n)}
    \prod_{\{i,j\}\in E(\hat g)}w_{ij}\,,}
    \label{eq:VolumeFormula}
\end{equation}
where the volume is normalised. The right-hand side is exactly the weighted spanning-tree polynomial. By Cayley's formula~\cite{Cayley:1889}, there are $n^{n-2}$ spanning trees on $n$ labelled vertices. The volume polynomial therefore contains precisely $n^{n-2}$ kinematic monomials, one for each undirected labelled tree. Each tree admits $2^{n-1}$ causal orientations.

Choosing the reference orientation of each edge to be $i\to j$ for $i<j$, we identify the kinematic factors appearing in~\eqref{eq:classical-schwinger} through the substitution
\begin{equation}
    w_{ij}\longmapsto c_{ij}\tau_{ij}\,, \qquad i<j.
\end{equation}
Under this substitution, each spanning-tree monomial becomes the corresponding kinematic factor $\mathcal K_{\hat g}(\tau)$, so the volume reproduces the sum  $\sum_{\hat g\in\operatorname{ST}(K_n)}\mathcal K_{\hat g}(\tau)$ appearing on the kinematic side of \eqref{eq:classical-schwinger}. 

The volume polynomial thus generates the kinematic factors of all the classical WQFT trees. Their causal orientations and Murua coefficients are supplied by the cone geometry developed in Section~\ref{sec:causality}.

The identification of the volume in \eqref{eq:VolumeFormula} with the Kirchhoff polynomial of the complete graph $K_n$ also provides a simple determinant representation. Since the kinematic polynomial is a sum over undirected spanning trees, we associate a symmetric weight $w_{ji}=w_{ij}$ with each edge and introduce the weighted graph Laplacian
\begin{equation}
    L_{ij}(w)=
    \begin{cases}
        \displaystyle\sum_{k\neq i}w_{ik}, & i=j,\\
        -w_{ij}, & i\neq j,
    \end{cases}
\end{equation}
Kirchhoff's matrix-tree theorem~\cite{Kirchhoff:1847,BOGNER_2010} then gives
\begin{equation}
    \operatorname{Vol}\Pi_n(w)
    =\det L^{(r)}(w),
\end{equation}
where $L^{(r)}$ denotes the matrix obtained by deleting any row $r$ of $L$ and the corresponding column.
 
For example, for $n=3$ we obtain
\begin{align}
    \operatorname{Vol}\Pi_3(w)
    &=
    \det
    \begin{pmatrix}
        w_{12}+w_{13} & -w_{12} \\
        -w_{12} & w_{12}+w_{23}
    \end{pmatrix}
    \nonumber\\
    &=
    w_{12}w_{13}+w_{12}w_{23}+w_{13}w_{23},
\end{align}
where each term corresponds to the normalised area of one of the three parallelograms in Figure~\ref{fig:K3-Pi3-tiling}.

The geometry also makes certain kinematic limits particularly transparent. For example, in the collinear limit $q_i\parallel q_j$, $c_{ij}=\frac12(q_i+q_j)^2\rightarrow0$ and the weight $w_{ij}=c_{ij}\tau_{ij}$ vanishes at fixed proper times. The corresponding generating segment disappears and the weighted permutohedron degenerates to the graphical zonotope of $K_n\setminus\{i,j\}$, where the edge $\{i,j\}$ has been deleted. Only spanning trees not containing this edge survive.

For $n=3$, taking $c_{12}\to0$ collapses two of the three parallelograms, as illustrated in Figure~\ref{fig:collinear-polytope}, leaving
\begin{equation}
    \left.\operatorname{Vol}\Pi_3(w)\right|_{w_{12}\rightarrow0}
    =w_{13}w_{23}.
\end{equation}
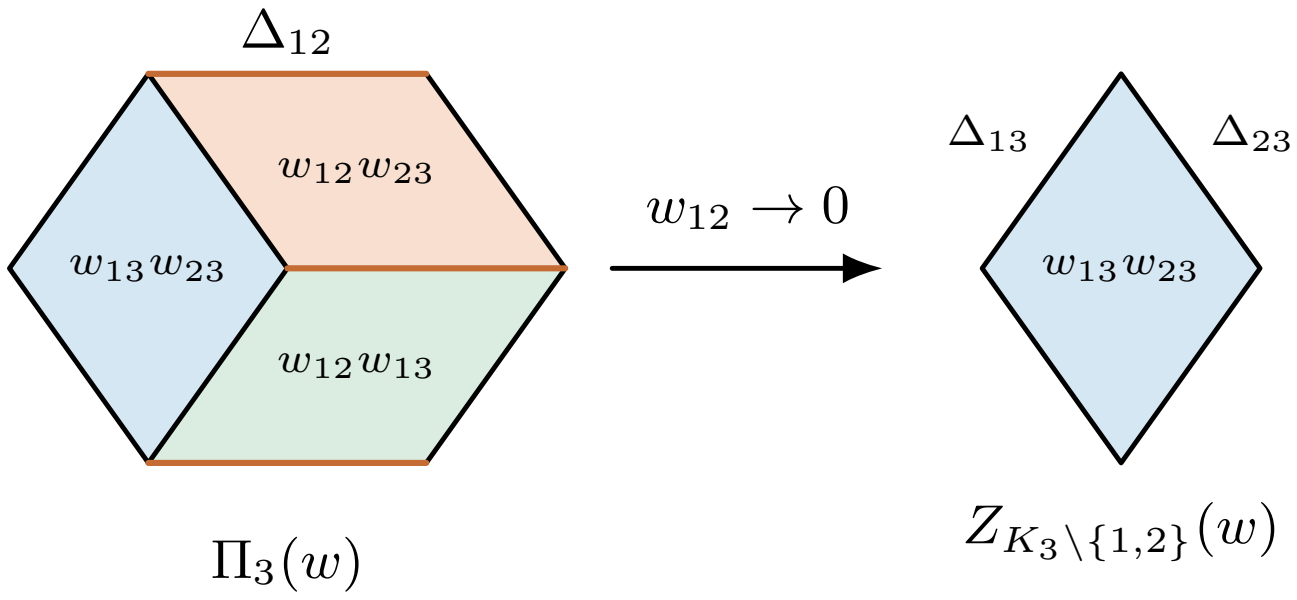
\begin{figure}[t]
\centering
\resizebox{\columnwidth}{!}{%
\begin{tikzpicture}[line join=round,line cap=round]
  \begin{scope}[xshift=-2.65cm]
    \coordinate (A) at (-1.6,0);
    \coordinate (B) at (-.8,1.12);
    \coordinate (C) at (.8,1.12);
    \coordinate (D) at (1.6,0);
    \coordinate (E) at (.8,-1.12);
    \coordinate (F) at (-.8,-1.12);
    \coordinate (O) at (0,0);
    \fill[fanblue!30] (A)--(B)--(O)--(F)--cycle;
    \fill[highlight!25] (B)--(C)--(D)--(O)--cycle;
    \fill[fangreen!30] (O)--(D)--(E)--(F)--cycle;
    \draw[thick] (A)--(B)--(C)--(D)--(E)--(F)--cycle;
    \draw[thick] (B)--(O)--(D) (O)--(F);
    \node[font=\scriptsize] at (-.8,0) {$w_{13}w_{23}$};
    \node[font=\scriptsize] at (.4,.56) {$w_{12}w_{23}$};
    \node[font=\scriptsize] at (.4,-.56) {$w_{12}w_{13}$};
    \draw[highlight!85!black,line width=1pt] (B)--(C) (E)--(F) (O)--(D);
    \node[above,font=\small] at (0,1.12) {$\Delta_{12}$};
    \node[below] at (0,-1.43) {$\Pi_3(w)$};
  \end{scope}
  \draw[-{Latex},thick] (-.78,0)--(.78,0)
    node[midway,above=3pt] {$w_{12}\to0$};
  \begin{scope}[xshift=2.15cm]
    \filldraw[fill=fanblue!30,thick]
      (-.8,0)--(0,1.12)--(.8,0)--(0,-1.12)--cycle;
    \node[font=\scriptsize] at (0,0) {$w_{13}w_{23}$};
    \node[above left,font=\scriptsize] at (-.4,.56) {$\Delta_{13}$};
    \node[above right,font=\scriptsize] at (.4,.56) {$\Delta_{23}$};
    \node[below] at (0,-1.23) {$Z_{K_3\setminus\{1,2\}}(w)$};
  \end{scope}
\end{tikzpicture}%
}
\caption{Collinear limit at three vertices. At fixed proper times,
$w_{12}\to0$ removes the generating segment $\Delta_{12}$.
The edges highlighted in orange shrink to zero, collapsing the two tiles containing this generator and leaving the parallelogram of normalised area
$w_{13}w_{23}$.}
\label{fig:collinear-polytope}
\end{figure}

\begin{figure}[t]
\centering
\resizebox{\columnwidth}{!}{%
\begin{tikzpicture}[line join=round,line cap=round]
  \foreach \xc/\soft in {-2.75/0,2.75/1}{
    \begin{scope}[shift={(\xc,2.15)}]
      \coordinate (g1) at (-.92,-.58);
      \coordinate (g2) at (.92,-.58);
      \coordinate (g3) at (0,.72);
      \coordinate (g4) at (0,-.03);
      \draw[thick] (g1)--(g2)--(g3)--cycle;
      \ifnum\soft=0
        \draw[highlight!85!black,thick] (g4)--(g1) (g4)--(g2) (g4)--(g3);
        \fill[highlight!85!black] (g4) circle(2pt);
        \node[font=\scriptsize,right=2pt] at (g4) {$4$};
        \node[below] at (0,-.87) {$K_4$};
      \else
        \node[below] at (0,-.87) {$K_3$};
      \fi
      \foreach \v in {1,2,3}{
    \fill (g\v) circle(1.7pt);
}

\node[below left=1.5pt,font=\scriptsize]  at (g1) {$1$};
\node[below right=1.5pt,font=\scriptsize] at (g2) {$2$};
\node[above=1.5pt,font=\scriptsize]      at (g3) {$3$};
    \end{scope}
  }
  \draw[-{Latex},thick] (-1.43,2.1)--(1.43,2.1)
      node[midway,above=3pt] {$q_4\to0$};
  \begin{scope}[shift={(-2.75,-1.15)}]
    \filldraw[fill=polyfilltwo,draw=black!75,line width=.5pt]
      (-1.2733,-0.9221) -- (-0.9381,-1.3034) -- (-0.0674,-1.6520) -- (-0.4025,-1.2708) -- cycle;
    \filldraw[fill=polyfill,draw=black!75,line width=.5pt]
      (0.9381,1.3034) -- (0.8708,0.6762) -- (1.1386,-0.3323) -- (1.4737,-0.7136) -- (1.5411,-0.0864) -- (1.2733,0.9221) -- cycle;
    \filldraw[fill=polyfilltwo,draw=black!75,line width=.5pt]
      (-1.4737,0.7136) -- (-1.5411,0.0864) -- (-0.9381,0.7462) -- (-0.8708,1.3735) -- cycle;
    \filldraw[fill=polyfill,draw=black!75,line width=.5pt]
      (-0.4025,-1.2708) -- (-0.0674,-1.6520) -- (0.8708,-1.3735) -- (1.4737,-0.7136) -- (1.1386,-0.3323) -- (0.2004,-0.6109) -- cycle;
    \filldraw[fill=polyfill,draw=black!75,line width=.5pt]
      (0.9381,1.3034) -- (0.0674,1.6520) -- (-0.8708,1.3735) -- (-0.9381,0.7462) -- (-0.0674,0.3976) -- (0.8708,0.6762) -- cycle;
    \filldraw[fill=polyfill,draw=black!75,line width=.5pt]
      (-0.9381,0.7462) -- (-1.5411,0.0864) -- (-1.2733,-0.9221) -- (-0.4025,-1.2708) -- (0.2004,-0.6109) -- (-0.0674,0.3976) -- cycle;
    \filldraw[fill=polyfilltwo,draw=black!75,line width=.5pt]
      (-0.0674,0.3976) -- (0.2004,-0.6109) -- (1.1386,-0.3323) -- (0.8708,0.6762) -- cycle;
    \draw[highlight!85!black,line width=.9pt] (0.8708,0.6762) -- (1.1386,-0.3323);
    \draw[highlight!85!black,line width=.9pt] (1.1386,-0.3323) -- (1.4737,-0.7136);
    \draw[highlight!85!black,line width=.9pt] (1.5411,-0.0864) -- (1.2733,0.9221);
    \draw[highlight!85!black,line width=.9pt] (1.2733,0.9221) -- (0.9381,1.3034);
    \draw[highlight!85!black,line width=.9pt] (-0.9381,0.7462) -- (-1.5411,0.0864);
    \draw[highlight!85!black,line width=.9pt] (-1.5411,0.0864) -- (-1.2733,-0.9221);
    \draw[highlight!85!black,line width=.9pt] (-0.4025,-1.2708) -- (0.2004,-0.6109);
    \draw[highlight!85!black,line width=.9pt] (0.2004,-0.6109) -- (-0.0674,0.3976);
    \draw[highlight!85!black,line width=.9pt] (-0.8708,1.3735) -- (-1.4737,0.7136);
    \draw[highlight!85!black,line width=.9pt] (-1.2733,-0.9221) -- (-0.9381,-1.3034);
    \draw[highlight!85!black,line width=.9pt] (-0.0674,-1.6520) -- (-0.4025,-1.2708);
    \draw[highlight!85!black,line width=.9pt] (0.8708,-1.3735) -- (1.4737,-0.7136);
    \node[below] at (0,-1.9) {$\Pi_4(w)$};
  \end{scope}
  \draw[-{Latex},thick] (-.88,-1.15)--(.88,-1.15)
      node[midway,above=3pt,font=\small] {$w_{i4}\to0$};
  \begin{scope}[shift={(2.75,-1.15)}]
    \filldraw[fill=polyfill,draw=black!75,thick] (-0.9381,-0.2786) -- (-0.0674,-0.6272) -- (0.8708,-0.3486) -- (0.9381,0.2786) -- (0.0674,0.6272) -- (-0.8708,0.3486) -- cycle;
    \node[below] at (0,-1.9) {$\Pi_3(w_{\rm hard})$};
  \end{scope}
\end{tikzpicture}%
}
\caption{Geometric interpretation of the single-soft limit. As $q_4\to0$, all kinematic weights associated with the soft particle vanish at fixed proper times. The corresponding generating segments, whose directions are highlighted in orange, shrink to zero, reducing the dimension of the permutohedron by one.}
\label{fig:soft-polytope}
\end{figure}
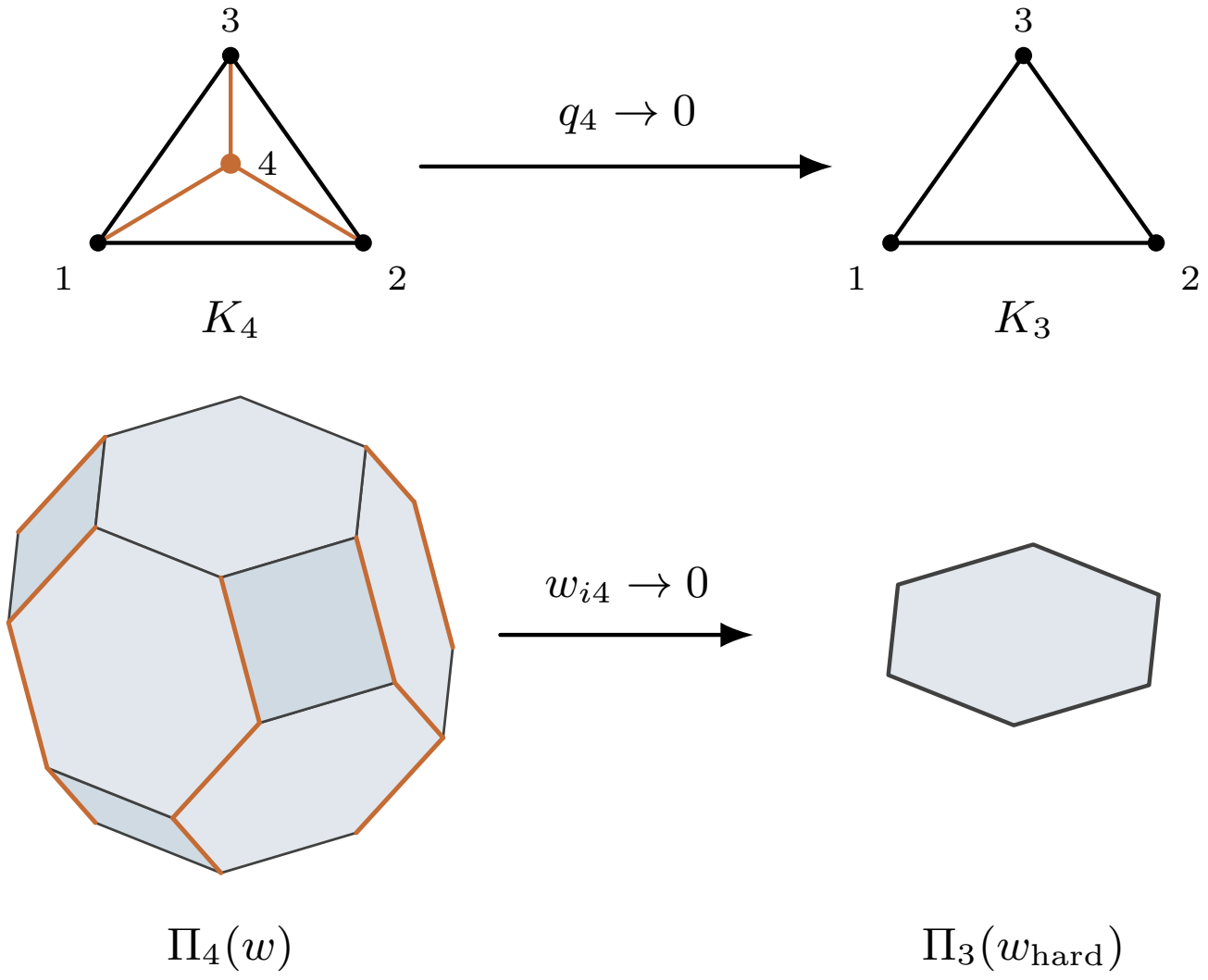

The soft limit has a different geometric interpretation. In the soft limit $q_j\to0$, all kinematic weights $w_{ij}$ involving this particle vanish at fixed proper times. The corresponding generating segments disappear, leaving the weighted permutohedron of the lower-point process. Hence,
\begin{equation}
    \Pi_n(w)
    \xrightarrow{q_j\to0}
    \Pi_{n-1}(w_{\mathrm{hard}})\,,
\end{equation}
where $w_{\mathrm{hard}}$ denotes the weights involving only the hard particles. Unlike the collinear limit, the soft limit reduces the dimension of the permutohedron from $n-1$ to $n-2$, as illustrated in Figure~\ref{fig:soft-polytope}. At the level of the spanning-tree polynomial, this follows from the fact that every spanning tree contains at least one edge incident on the soft particle.

The geometric construction of the kinematic factors is not restricted to Magnus amplitudes. Due to the sum rule for Murua coefficients~\eqref{eq:Muruasumrule}, the same spanning-tree polynomial appears in ordinary classical scalar multiple-emission amplitudes~\cite{Bautista:2026ozj}. The volume polynomial of the weighted permutohedron thus encodes a kinematic structure common to the classical limit of both ordinary amplitudes and Magnus amplitudes.

\section{Causal geometry at three vertices}
\label{sec:examples}

We now illustrate the geometric construction of Murua coefficients and the contraction rule for five-point Magnus amplitudes, corresponding to trees on three emission vertices. For $n=3$, the region with all times identified represents the origin; a region with two proper times identified defines a ray; a totally ordered region defines a two-dimensional cone.

\paragraph{Directed chain}
The chain
\begin{equation}
g_{\text{chain}}=
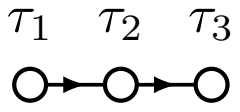
    \begin{tikzpicture}[baseline={([yshift=-2ex]current bounding box.center)}, thick,scale=1]
        \draw[massive, causArrow] (0,0) -- (0.6, 0);
        \draw[massive, causArrow] (0.6, 0) -- (1.2, 0);
     
        \draw[fill=white] (0,0) circle(3pt);
        \draw[fill=white] (0.6,0) circle(3pt);
        \draw[fill=white] (1.2,0) circle(3pt);
        
        \node[yshift=0.4cm]  at (0,0)       {$\tau_1$};
        \node[yshift=0.4cm] at (0.6,0)   {$\tau_2$};
        \node[yshift=0.4cm] at (1.2,0)     {$\tau_3$};
        \end{tikzpicture} \ ,\qquad \tau_1\leq \tau_2\leq \tau_3\,,
\end{equation}
defines a causal region containing the following numbers of braid cones of each dimension:
\begin{equation}
(f_0,f_1,f_2)=(1,2,1)\,,
\end{equation}
represented in the braid fan as the orange cone:
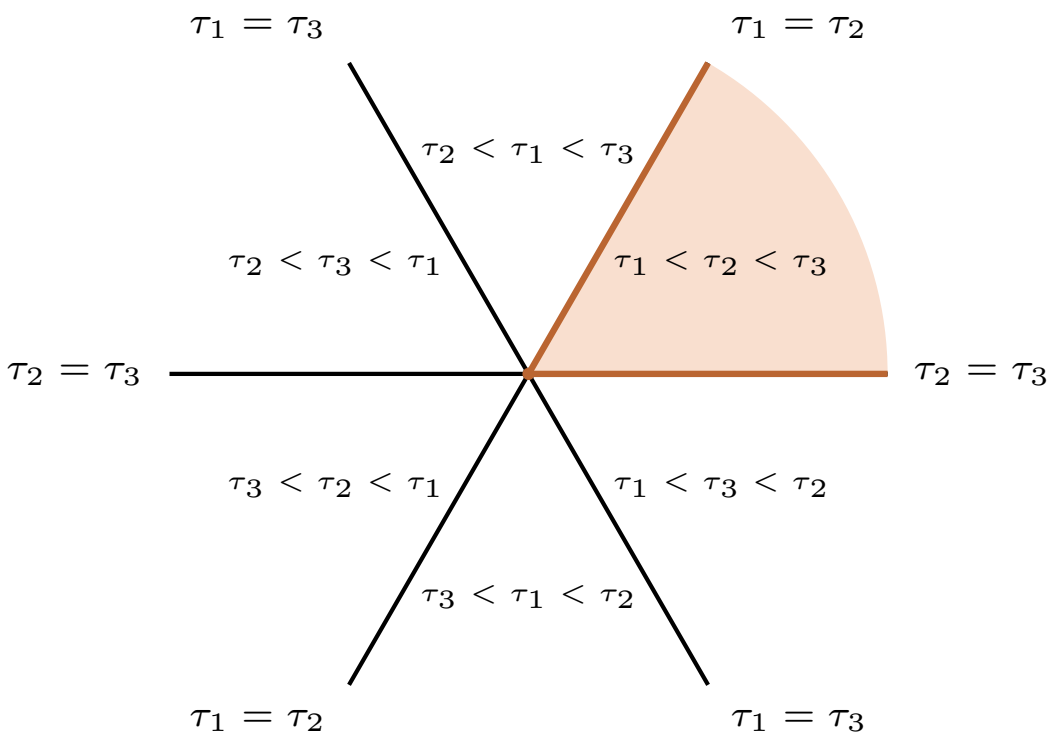
\begin{center}
\begin{tikzpicture}[scale=.95]
  \fill[highlight!25] (0,0)--(0:2.5) arc[start angle=0,end angle=60,radius=2.5]--cycle;
  \braidfanbase
  \draw[very thick,highlight!80!black] (0,0)--(0:2.5);
  \draw[very thick,highlight!80!black] (0,0)--(60:2.5);
\filldraw[highlight!80!black] (0,0) circle (1pt);
\end{tikzpicture}
\end{center}
Therefore, from \eqref{eq:GeometricMuruawithf}, we have
\begin{equation}
    \omega(g_{\text{chain}}) = 1-2\!\left(\frac{1}{2}\right)+\frac{1}{3} = \frac{1}{3}\,.
\end{equation}

\paragraph{Directed fork} The fork
\begin{equation}
g_{\text{fork}}=
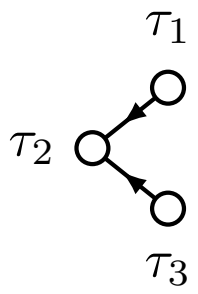
    \begin{tikzpicture}[baseline={([yshift=-.8ex]current bounding box.center)}, thick, scale=1]
    \draw[causArrow] (0.5,0.4) -- (0,0);
    \draw[causArrow] (0.5,-0.4) -- (0,0);

    \draw[fill=white] (0,0) circle(3pt);
    \draw[fill=white] (0.5,0.4) circle(3pt);
    \draw[fill=white] (0.5,-0.4) circle(3pt);

    \node[xshift=-0.4cm] at (0,0) {$\tau_2$};
    \node[yshift=0.4cm] at (0.5,0.4) {$\tau_1$};
    \node[yshift=-0.4cm] at (0.5,-0.4) {$\tau_3$};
\end{tikzpicture} \ , \qquad \tau_1\leq \tau_2\,,\quad  \tau_3\leq \tau_2\,,
\end{equation}
defines a causal region containing the following numbers of braid cones of each dimension:
\begin{equation}
(f_0,f_1,f_2)=(1,3,2)\,,
\end{equation}
represented in the braid fan as the green cone:
\begin{center}
\begin{tikzpicture}[scale=.95]
  \fill[fangreen!30] (0,0)--(240:2.5) arc[start angle=240,end angle=360,radius=2.5]--cycle;
  \braidfanbase
  \draw[very thick,fangreen!80!black] (0,0)--(240:2.5);
  \draw[very thick,fangreen!80!black] (0,0)--(300:2.5);
  \draw[very thick,fangreen!80!black] (0,0)--(360:2.5);
  \filldraw[fangreen!80!black] (0,0) circle (1pt);
\end{tikzpicture}
\end{center}
So, from \eqref{eq:GeometricMuruawithf},
\begin{equation}
\omega(g_{\text{fork}}) = 1-3\!\left(\frac12\right)+2\!\left(\frac13\right) = \frac16.
\end{equation}

\paragraph{Geometric interpretation of the contraction rule}
The two orientations
\begin{equation}
  g_{\text{chain}}=g_+=
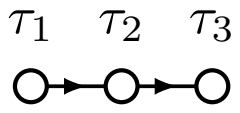
    \begin{tikzpicture}[baseline={([yshift=-2ex]current bounding box.center)}, thick,scale=1]
        \draw[massive, causArrow] (0,0) -- (0.6, 0);
        \draw[massive, causArrow] (0.6, 0) -- (1.2, 0);
     
        \draw[fill=white] (0,0) circle(3pt);
        \draw[fill=white] (0.6,0) circle(3pt);
        \draw[fill=white] (1.2,0) circle(3pt);
        
        \node[yshift=0.4cm]  at (0,0)       {$\tau_1$};
        \node[yshift=0.4cm] at (0.6,0)   {$\tau_2$};
        \node[yshift=0.4cm] at (1.2,0)     {$\tau_3$};
        \end{tikzpicture},
  \quad
  g_{\text{fork}}=g_-=
    
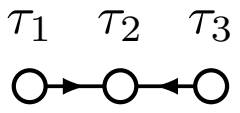
\begin{tikzpicture}[baseline={([yshift=-2ex]current bounding box.center)}, thick,scale=1]
        \draw[massive, causArrow] (0,0) -- (0.6, 0);
        \draw[massive, causArrow] (1.2, 0) -- (0.6, 0);
     
        \draw[fill=white] (0,0) circle(3pt);
        \draw[fill=white] (0.6,0) circle(3pt);
        \draw[fill=white] (1.2,0) circle(3pt);
        
        \node[yshift=0.4cm]  at (0,0)       {$\tau_1$};
        \node[yshift=0.4cm] at (0.6,0)   {$\tau_2$};
        \node[yshift=0.4cm] at (1.2,0)     {$\tau_3$};
        \end{tikzpicture},
\end{equation}
differ only by reversing the edge
between vertices $2$ and $3$. Their causal regions therefore impose opposite inequalities, $\tau_2\leq\tau_3$ and $\tau_3\leq\tau_2$, so their overlap lies on the boundary $\tau_2=\tau_3$.
On this boundary the vertices are identified in proper time, precisely as in the contracted graph. Hence
\begin{equation}
    C_{g_+}\cap C_{g_-}=C_{g/e}\,,
\end{equation}
In the present example, the overlap, highlighted in red, consists of one zero-dimensional cone and one one-dimensional cone:
\begin{center}
\begin{tikzpicture}[scale=.95]
  \fill[highlight!25] (0,0)--(0:2.5) arc[start angle=0,end angle=60,radius=2.5]--cycle;
  \fill[fangreen!30] (0,0)--(240:2.5) arc[start angle=240,end angle=360,radius=2.5]--cycle;
  \braidfanbase
  \draw[very thick,red] (0,0)--(0:2.5);
  \draw[very thick,fangreen!80!black] (0,0)--(240:2.5);
  \draw[very thick,fangreen!80!black] (0,0)--(300:2.5);
  \draw[very thick,highlight!80!black] (0,0)--(60:2.5);
  
  \filldraw[red] (0,0) circle (1pt);
\end{tikzpicture}
\end{center}
Hence
\begin{equation}
      \omega(g/e)=\sum_{\sigma_\pi\subseteq \,C_{g_+}\cap \,C_{g_-}}
    \frac{(-1)^{\dim\sigma_\pi}}
         {\dim\sigma_\pi+1}
    =
    1-\frac12
    =
    \frac12 .
\end{equation}
On the other hand,
\begin{equation}
    \omega(g_+)+\omega(g_-)
    =
    \frac13+\frac16
    =
    \frac12.
\end{equation}
Thus the sum of the Murua coefficients of the two orientations is exactly the geometric weight of their overlap, which is the causal cone of the contracted graph.

\section{Conclusions}
\label{sec:conclusions}
In this paper we have uncovered a common geometry underlying the causal and kinematic structures of classical Magnus Compton amplitudes. 

On the causal side, the partial ordering of Schwinger proper times associated with a directed tree selects a region of the braid fan. The Murua coefficient is obtained by counting the cones contained in this region, with a universal weight depending only on their dimension. This construction provides a geometric interpretation of the contraction rule and the sum rule, as well as an algebraic interpretation in terms of the first Eulerian idempotent of the Tits algebra.

On the kinematic side, the spanning-tree polynomial arises as the volume of a weighted permutohedron, with its determinant representation following from Kirchhoff's matrix-tree theorem. The geometry also provides a natural distinction between collinear and soft limits: a collinear limit removes a generating segment, whereas a soft limit
reduces the permutohedron to that of the lower-point process. The sum rule for Murua coefficients relates the rational spanning-tree structures of classical Magnus amplitudes and ordinary classical scalar multiple-emission amplitudes~\cite{Bautista:2026ozj}, whose kinematic factors can therefore be generated by the same volume polynomial. 

Since the braid fan is the normal fan of the permutohedron, the Murua coefficients can equivalently be obtained from a weighted sum over its faces. Causality and kinematics are thus encoded by the faces and volume of the same polytope.

The geometric construction also provides a new perspective on the relation between Murua coefficients and web-mixing matrices observed in~\cite{Brandhuber:2026dkd}, suggesting a polytopal interpretation of the combinatorial structures underlying Wilson line exponentiation. It would be interesting to investigate whether further identities from polytope combinatorics and the theory of graph Laplacians translate into new relations between Magnus amplitudes.

A natural next step is to extend the kinematic construction to theories with more involved kinematic structures, such as scalar QED and gravity, and to understand how the geometry generalises at loop level, where the Magnus expansion involves graphs beyond trees. More generally, we hope that the interplay between causality, kinematics and geometry uncovered here will provide a starting point for a more intrinsic construction of classical Magnus amplitudes.

\begin{acknowledgments}
    We thank Andreas Brandhuber, Graham R. Brown, Gabriele Travaglini and Pablo Vives Matasan for insightful discussions and valuable comments on the manuscript. We also thank Dyako Arif and Paolo Pichini for useful discussions on this paper and related topics. The author is supported by a Science and Technology Facilities Council (STFC) quota studentship. ChatGPT 5.5 was used to assist with manuscript organisation and literature-related discussions. 
\end{acknowledgments}

\appendix
\section{Proof of the contraction rule}
\label{app:contraction}
Let $g_+$ and $g_-$ be two directed trees which differ only by the orientation of a single edge $e=\{i,j\}$, with
\begin{equation}
    i\to j \quad\text{in }g_+,
    \qquad
    j\to i \quad\text{in }g_-.
\end{equation}
Let
\begin{equation}
    h:=g_+\setminus e  =g_-\setminus e
\end{equation}
denote the disconnected graph obtained by deleting this edge, distinct from the operation $g/e$ which contracts that edge.  Since the remaining causal relations are the same in the two orientations, their causal cones may be written as
\begin{equation}
    C_{g_+}
    =
    C_h\cap\{\tau_i\leq\tau_j\},
    \qquad
    C_{g_-}
    =
    C_h\cap\{\tau_j\leq\tau_i\}.
\end{equation}
Every point of $C_h$ satisfies either $\tau_i\leq\tau_j$ or $\tau_j\leq\tau_i$, and hence
\begin{equation}
    C_{g_+}\cup C_{g_-}=C_h.
\end{equation}
Their intersection instead requires both inequalities, so that
\begin{equation}
    C_{g_+}\cap C_{g_-}
    =
    C_h\cap\{\tau_i=\tau_j\}.
\end{equation}
The condition $\tau_i=\tau_j$ identifies the two vertices in the proper-time ordering.  Under this identification, the common region is precisely the causal cone of the graph in which $e$ is contracted:
\begin{equation}
    C_{g_+}\cap C_{g_-}=C_{g/e}.
\end{equation}
For any region $C$ which is a union of cones of the braid fan, define its geometric Murua weight by
\begin{equation}
    \omega (C)
    :=
    \sum_{\sigma_\pi\subseteq C}
    \frac{(-1)^{\dim\sigma_\pi}}
         {\dim\sigma_\pi+1}.
\end{equation}
For the causal cone of a directed graph this is precisely the geometric formula for its Murua coefficient,
\begin{equation}
     \omega(C_g)=\omega(g)=\Omega'_{P_g}(0).
\end{equation}
We use the set relation
\begin{equation}
    \omega(C_1)+ \omega(C_2) = \omega (C_1\cup C_2) + \omega (C_1\cap C_2)\,,
\end{equation}
and applying this to the two orientations gives
\begin{align}
    \label{eq:Muruainclusionexclusion}
    \omega(g_+)+\omega(g_-)
    &=
    \omega(C_h)+\omega(C_{g/e}).
\end{align}
It remains to show that the first term vanishes.  Deleting an edge from a tree disconnects it into two non-empty components,
\begin{equation}
    h=h_1\sqcup h_2.
\end{equation}
There are no order relations between the two components, so assigning integer values between $1$ and $m$ to the vertices of $h$, subject to its causal relations, amounts to making independent assignments on each component. Consequently the order polynomial factorises,
\begin{equation}
    \Omega_{P_h}(m) = \Omega_{P_{h_1}}(m)\, \Omega_{P_{h_2}}(m).
\end{equation}
Since both components are non-empty,
\begin{equation}
    \Omega_{P_{h_1}}(0) = \Omega_{P_{h_2}}(0) = 0,
\end{equation}
and therefore $\Omega'_{P_h}(0)=0$. Thus
\begin{equation}
    \omega(C_h)=0,
\end{equation}
and \eqref{eq:Muruainclusionexclusion} reduces to
\begin{equation}
    \omega(g_+)+\omega(g_-)=\omega(g/e).
\end{equation}
This proves the Murua contraction rule directly from the geometry of the causal cones.

\bibliography{ScatEqGeom}

\end{document}